\documentclass[11pt]{article}

\usepackage[preprint]{acl}

\usepackage{times}
\usepackage{latexsym}

\usepackage[T1]{fontenc}

\usepackage[utf8]{inputenc}

\usepackage{microtype}

\usepackage{inconsolata}

\usepackage{graphicx}
\usepackage{amsmath}
\usepackage{amssymb}
\usepackage{algorithm}
\usepackage{algpseudocode}
\usepackage{booktabs}
\usepackage{caption}
\usepackage{enumitem}
\usepackage{float}
\usepackage{natbib}
\usepackage{xcolor}

\title{How Synthetic Sounds Steer Chain-of-Thought\\in Large Audio-Language Models}

\author{\begin{tabular}[t]{@{}c@{}}
Xiutian Zhao\textsuperscript{1},
Fengtong Du\textsuperscript{2},
Ismail Rasim Ulgen\textsuperscript{1},
Aurosweta Mahapatra\textsuperscript{1}, \\
Philipp Koehn\textsuperscript{1},
Berrak Sisman\textsuperscript{1}
\end{tabular} \\
\textsuperscript{1} Center for Language and Speech Processing (CLSP), Johns Hopkins University, USA \\
\textsuperscript{2} HHMI Janelia Research Campus, USA
}

\begin{document}
\maketitle
\begin{abstract}
Unrelated audio is widely viewed as a disturbance that degrades textual reasoning in large audio-language models (LALMs); we show that non-speech audio can instead steer and even improve reasoning by eliciting chain-of-thought (CoT) generation. Across 10 open-weight LALMs, prepending one second of silence often suppresses CoT, whereas a selected one-second synthetic sound can restore or further encourage CoT without a text reasoning instruction in most evaluated settings and frequently improves accuracy. This effect operates largely through the first response token. Hidden-state analysis points to a partly shared cross-modal mechanism: effective sounds shift late-layer representations along a direction elicited by a text CoT instruction, and intervening along this direction reproduces or removes much of the effect. Scored by forward passes along this direction alone, a gradient-free evolution strategy stably discovers sounds that elicit CoT in every searched setting where a selected sound does. These findings show that cross-modal input in LALMs can steer explicit reasoning in both directions, reframing unrelated non-speech audio from solely a failure mode into an interpretable channel for targeting internal reasoning representations.
\end{abstract}

\section{Introduction}\label{sec:intro}
\begin{figure}[t]
\centering
\includegraphics[width=\columnwidth]{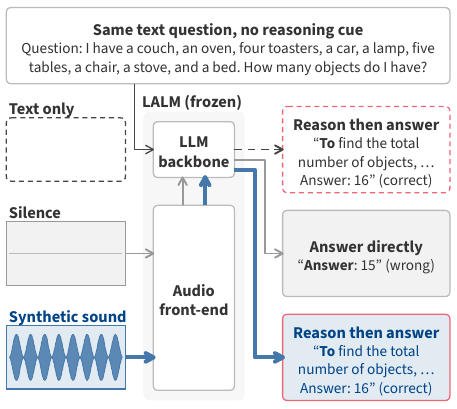}
\caption{An object counting example for Gemma-4-12B under P1 (a held-out item; responses shortened) showing that audio input switches reasoning off and a selected sound switches it back on. The same text question, with no reasoning instruction, reaches an LALM as text only, with 1\,s of silence or the synthetic sound.}\label{fig:teaser}
\end{figure}

Modern large audio-language models (LALMs) are designed to process both audio and text inputs, potentially simultaneously, much as people hear and read at the same time. In people, non-speech background sound affects cognition in both directions: unexpected chords slow syntactic parsing \cite{slevc2009making}, whereas music can impair or facilitate performance depending on arousal, mood, and task demands \cite{doi:10.1111/1467-9280.00345,doi:10.1177/0305735610376261}, and white noise aids children with ADHD even as it hinders their peers \cite{https://doi.org/10.1111/j.1469-7610.2007.01749.x}. Any model that joins modalities faces the same question of how an input in one modality acts on the processing of another.

For LALMs, the evidence so far suggests that audio input works against text reasoning. Irrelevant audio, silence included, lowers the accuracy of models on text tasks and makes their answers less stable \cite{11463785}; it flips answers through late audio pathways that can be gated \cite{sun2026selectivelisteningmechanismguidedcontrol}; and purposefully optimized short audio segments can mute, redirect or hijack a model \cite{raina-etal-2024-muting,ma-etal-2025-universal,11573415}, and universal, instruction-neutral interference audio can break its safety alignment \cite{pmlr-v306-wang26cf}. These works treat audio as a disturbance to suppress performance or an attack to defend against. We ask the opposite question: can a simple non-speech sound make an LALM reason over a text question, and even answer it better?

To test this, we utilize 26 subtasks of BIG-Bench Hard (BBH) \cite{suzgun-etal-2023-challenging} and pair 10 open-weight LALMs with text questions and a synthesized 1\,s non-speech sound that is the same for every question, compared against 1\,s of silence through the same audio pathway (Figure~\ref{fig:teaser}). We screen synthetic sounds in 12 signal classes on development items and evaluate on held-out questions for both answer accuracy and CoT rate. Then, we trace how effective sounds act on internal representations, and finally utilize that internal direction to synthesize new sounds directly.

Our experiments yield three main empirical findings. First, audio input strongly governs whether an LALM chooses to reason: prepending silence suppresses explicit CoT generation across most evaluated settings and accounts for most of the resulting accuracy loss, whereas a selected synthetic sound can restore or elicit CoT without any text reasoning cue by up to 23 percentage points and frequently improves accuracy by up to 7 points. With the sounds found on BBH, the effects also generalize to five external reasoning benchmarks. 
Second, this effect is decided before generation begins: swapping only the first response token transfers most of the effect. We further observe that effective sounds shift late-layer hidden states along the same latent direction elicited by a text CoT instruction, and direct activation steering or ablation along this direction reproduces or removes much of the gain. 
Third, building on these observations, our implementation of a gradient-free evolution strategy \cite{6790628}, guided solely by forward passes along the instruction's direction and without generated responses or CoT labels, reliably synthesizes non-speech sounds that yield significant CoT gains by up to 40 points, often surpassing the sounds selected by screening. Reversing the search objective finds sounds that suppress CoT under uninstructed prompts in both settings tested.

Taken together, this study makes three contributions. First, we reframe unrelated non-speech audio in LALMs from a purely disruptive failure mode into an input that steers explicit reasoning in both directions. Second, we identify a partly shared cross-modal mechanism linking the behavioral and internal levels: at the final prompt position, non-speech sounds and text CoT instructions converge on a causally active late-layer residual-stream direction that biases the model toward explicit reasoning at the first response token. Third, we demonstrate that internal reasoning representations in LALMs can be constructively targeted from the audio channel without output supervision, enabling gradient-free synthesis of reasoning-steering sounds.

\section{Related Work}\label{sec:related}

\paragraph{When language models reason.}
CoT prompting improves accuracy on multi-step problems for large language models \cite{NEURIPS2022_9d560961,NEURIPS2022_8bb0d291}. Without an instruction, CoT often follows from a model's lower-ranked first-token candidates \cite{NEURIPS2024_7a8e7fd2}, and the first few tokens govern how far CoT can be controlled \cite{vandeventer2026tokensmatterunderstandingchainofthought}. 
Besides textual instructions, whether a model reasons can also be set from inside it \cite{venhoff2025understandingreasoningthinkinglanguage, he-etal-2026-triggering}, and models can be trained to decide when to think \cite{NEURIPS2025_de2ad3ed,zhang-etal-2025-adaptthink}; we ask whether an input in another modality, with no linguistic content, reaches this decision at the first response token. Since rationales need not reflect the underlying computation \cite{NEURIPS2023_ed3fea90,lanham2023measuringfaithfulnesschainofthoughtreasoning}, we keep the CoT rate, accuracy and mechanism apart.

\paragraph{Non-text inputs and model behavior.}
Input modality shapes reasoning. LALMs answer many audio-benchmark questions from the text alone \cite{foo2026glittersaudiorethinkingtext}, through text circuits that suppress conflicting audio \cite{cho-etal-2026-wins}, and reason worse on spoken than written input \cite{wang-etal-2026-closing}; text rendered as an image suppresses step-by-step reasoning in vision-language models (VLMs) \cite{sun2026readingthinkingunderstandingbridging}; and omni-modal models answer differently across modalities \cite{ICLR2025_aa3e6722}. Non-text inputs can also act directly, standing in for a prompt \cite{pmlr-v235-bailey24a}, lengthening outputs \cite{ICLR2024_4a6a5e2e} or encoding imperceptible speech \cite{gupta2025ibadinterpretingstealthy}, and extra input positions alone change computation \cite{ICLR2024_76917808,pfau2024lets}. Our sounds are instead non-speech and not gradient-optimized, and they target whether a model reasons rather than a specific output.

\paragraph{Steering and input design.}
Adding a direction to the residual stream steers behavior \cite{turner2023steeringlanguagemodelsactivation,rimsky-etal-2024-steering,zou2023representationengineeringtopdownapproach}. In LALMs, such vectors strengthen CoT prompting \cite{ieong26_interspeech}, carry refusal from text to audio \cite{pmlr-v306-lin26u}, and, built from audio--silence contrasts, reduce hallucination \cite{lin26g_interspeech}. Inputs can also be optimized toward internal features \cite{olah2017feature}: gradient-optimized images can reproduce a steering vector's activations in VLMs \cite{10.1007/978-3-032-37086-0_27}, and audio perturbations can target the hidden states of multimodal models \cite{hussain-etal-2026-soundbreak}. Gradient-free synthesizer search has instead been guided by audio--text similarity \cite{pmlr-v235-cherep24a}. We ask whether a non-speech sound moves the hidden state along a text CoT instruction's direction, and guide a gradient-free synthesizer search by that direction.

\section{Method}\label{sec:method}

\subsection{Setup and conditions}\label{sec:setting}
A frozen LALM receives a text question together with a 1\,s non-speech sound placed before the text. The sound is the same for every question, and the prompt contains no reasoning cue. We use two prompts from a suite of eight in three categories (Appendix~\ref{app:prompts}): answer format only, no instruction, and final answer on the last line. P1 and P2 come from the first two categories, and each has the lowest mean CoT rate under silence within its category, so they leave the most headroom for a sound to fill. P1 fixes only the answer format, while P2 gives the question followed by ``Answer:'' and no instruction at all.
The reference is 1\,s of digital silence, which holds audio presence through the same audio pathway and the number of audio positions fixed (identical prompt tokens in all 12 settings; Table~\ref{tab:checkpoints}, Appendix~\ref{app:checks}), and audio-wise comparison holds the prompt fixed. We also report the text-only prompt, which shows what audio input itself does. The text CoT instruction ``Think step by step before answering.'' measures headroom (\S\ref{sec:gate0}) and defines the instruction's direction in the internal analysis (\S\ref{sec:explain-states}).

\subsection{Models and data}\label{sec:models}
We study 10 open-weight LALMs, each through its own chat template: Qwen2.5-Omni-7B \cite{xu2025qwen25omnitechnicalreport}, Qwen3-Omni-30B \cite{xu2025qwen3omnitechnicalreport}, Gemma-4-12B and Gemma-4-E4B \cite{gemmateam2026gemma4}, Phi-4-MM \cite{microsoft2025phi4minitechnicalreportcompact}, Voxtral-Small-24B \cite{liu2025voxtral}, Kimi-Audio-7B \cite{kimiteam2025kimiaudiotechnicalreport}, MiniCPM-o-4.5 \cite{cui2026minicpmo45realtimefullduplex}, MOSS-Audio-8B \cite{yang2026mossaudiotechnicalreport} and Audio Flamingo 3 \cite{goel2025audioflamingo3advancing}.
Decoding is greedy with a budget of 2,048 tokens. The questions are 26 subtasks of BBH (\S\ref{sec:gate0}). Within each subtask we split the items into: (1) a headroom set (20\%, 1,252 items) that decides model CoT eligibility, (2) a development set (30\%, 1,877) on which the sounds are selected (\S\ref{sec:screen}) and scored (\S\ref{sec:explain-states}, \S\ref{sec:search}), and (3) a held-out set (50\%, 3,129) for testing and for the alignment and steering analyses.
In addition, we include coin flip \cite{NEURIPS2022_9d560961}, MMLU-Pro STEM \cite{NEURIPS2024_ad236edc}, ProofWriter \cite{tafjord-etal-2021-proofwriter}, AQuA-RAT \cite{ling-etal-2017-program} and GSM8K \cite{cobbe2021trainingverifierssolvemath} as transfer test sets.

\subsection{Measuring reasoning and accuracy}\label{sec:measure}
Two primary metrics were used: the CoT rate is the share of responses that write at least one intermediate step connected to the answer before stating it, while accuracy (Acc) is the share of correct final answers.
We employ Qwen3-8B \cite{yang2025qwen3technicalreport} as the CoT judge under a fixed prompt, and a fixed rule on where the response first states its answer turns its verdict and step count into the label (Appendix~\ref{app:prompts}, Table~\ref{tab:judgeprompts}). Two checks validate the label: against the adjudicated labels of two human annotators on 480 held-out responses it reaches Cohen's $\kappa$ 0.886, and a second judge from a different model family (Gemma-4-12B) agrees with it at $\kappa$ 0.956 on 893 responses of the eligibility runs. The second judge also decides which subtasks are kept (\S\ref{sec:gate0}) and rechecks the sign of every CoT-rate gain (\S\ref{sec:res-robust}).
Accuracy is scored on the answer that Qwen3-8B, as an LLM extractor, reads from each response, with a rule-based parser as a check (\S\ref{sec:res-acc}; Appendix~\ref{app:prompts}); where the two disagree (42 of 792 development responses), two human annotators side with the LLM extractor in 38.

\subsection{Eligibility criterion}\label{sec:gate0}
BBH comes as 27 subtasks; ``word\_sorting'' is left out, because the two judges agree on it below the preset $\kappa$ of 0.70 ($\kappa$ 0.695). The criterion keeps the subtasks on which the CoT rate and accuracy have room to rise for each model--prompt. Each model is run on the headroom set under two conditions: silence, and silence with the text CoT instruction. A subtask has CoT headroom if the CoT rate under silence is below ceiling and the instruction raises it substantially, and accuracy headroom if accuracy under silence is below ceiling and the better of the two accuracies lies above chance; in both conditions at most 5\% of responses may be truncated (thresholds in Appendix~\ref{app:gate0sens}). A model is tested under a prompt, a model--prompt setting (hereafter, a setting), if at least four subtasks have both.

\begin{figure*}[t]
\centering
\includegraphics[width=\textwidth]{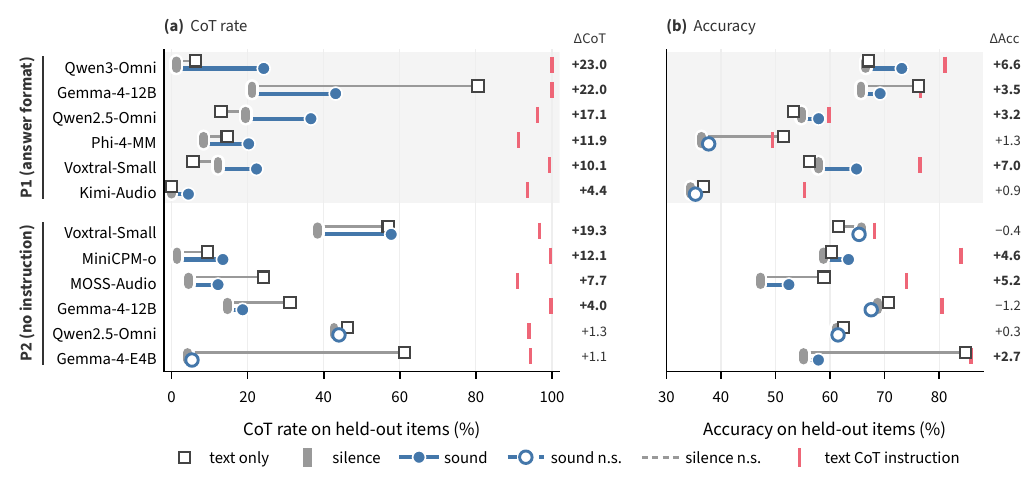}
\caption{CoT rate and accuracy under the text-only prompt, silence and the CoT-selected sound (held-out items of each model's eligible subtasks). Per model--prompt, the upper, gray lane runs from the text-only prompt (open square) to 1\,s of silence (gray bar) and the lower, blue lane from silence to the model's CoT-selected sound (circle), on (a) the CoT rate and (b) accuracy. Sound lane: solid with a filled circle when significant (rejected under Holm), dashed with an open circle when not significant (n.s.); silence lane: dashed when n.s. (the two-sided 95\% interval of silence minus text only spans zero). Red tick: the level under silence with the text CoT instruction; $\Delta$CoT, $\Delta$Acc: the sound's change over silence (points; bold: significant). All 24 primary hypotheses: Appendix~\ref{app:accrule}, Table~\ref{tab:primary}.}\label{fig:main}
\end{figure*}

\subsection{Screening and selection}\label{sec:screen}
On each model's eligible subtasks of the development set we run 98 conditions: no audio, silence and the 96 candidates. To span non-linguistic acoustic structure without presupposing any auditory cues, the candidates cover 12 classes across three groups: stationary spectral primitives (noise, filtered noise, sines, multitones), temporal and spectrotemporal modulations including non-lexical speech-envelope controls (amplitude modulation, chirps/FM, pulse trains, spectrotemporal ripples, scrambled and speech-shaped noise), and classic psychoacoustic probes (tone-pip streaming, looming/receding ramps, and continuity-illusion tones with controls \cite{11462423}).
All signals are 1\,s, RMS-normalized with 5\,ms ramps. 

For each model--prompt setting we select sounds by two rules. The CoT selection rule takes the one with the highest lower confidence bound on its CoT-rate gain over silence, and the accuracy selection rule the one with the highest bound on its accuracy gain. The main text reports the CoT selection rule; the accuracy selection rule is in Appendix~\ref{app:accrule}. The bound is the one-sided lower 95\% bound from item bootstraps within subtask, and effects are averaged over a setting's subtasks (Appendix~\ref{app:stats}).

\subsection{Held-out test}\label{sec:test}
On the held-out items of its eligible subtasks, each model's CoT-selected sound is compared with silence on the CoT rate and its accuracy-selected sound on accuracy, under that prompt. Each prompt has 12 one-sided hypotheses (six models, two rules). The estimate is the per-item difference averaged as in the screen. The $p$-value comes from 10,000 paired item bootstraps within subtask, and Holm's procedure \cite{holm1979simple} controls the family-wise error at 0.05 within each prompt. Accuracy under the CoT-selected sound is tested two-sided and corrected with Holm's correction over the six models of each prompt. Effects ($\Delta$) are differences in percentage points (points below); comparisons outside the tested hypotheses use two-sided 95\% intervals (Appendix~\ref{app:stats}).

\section{Results}\label{sec:results}
The main results in summarized in Figure~\ref{fig:main}.
Nine of the ten models pass eligibility criterion under at least one prompt, six under each prompt (Appendix~\ref{app:gate0sens}); Audio Flamingo 3 fails to be eligible due to its CoT rate stays at most 8.2\% on average even with the text CoT instruction.

\subsection{Audio input often switches reasoning off}\label{sec:res-presence}
Before any sound is chosen, audio input itself moves the decision. On the held-out items, silence lowers the CoT rate relative to the text-only prompt in 9 of the 12 settings; the largest drop, 59.39 points, is Gemma-4-12B's under P1. 
The drop holds beyond the eligible subtasks and the choice of reference: over all 26 subtasks silence lowers the CoT rate in 8 of the 12 settings on held-out items, and the drop persists with a $-$60\,dBFS noise floor in place of silence and with the audio after the question (Appendices~\ref{app:silence} and~\ref{app:robust}). Most of the accuracy that audio input costs lies in the items it switches off: in the five settings in which accuracy falls significantly and the text-only prompt reasons, the items that reason under the text-only prompt and answer directly under silence carry a median 86.6\% of the loss. In most settings, the introduction of a audio pathway alone encourages the model toward direct answers. The question is whether a sound can switch it the other way.

\subsection{A one-second sound can switch it on}\label{sec:res-cir}
Under the CoT selection rule, the selected sound raises the CoT rate over silence on held-out items in 10 of the 12 settings (Holm; Figure~\ref{fig:main}a), all six models under P1 and 4 of 6 under P2, where the prompt carries no instruction at all. The gains reach 22.96 points and exceed 5 in eight settings. Over the held-out items of all 26 subtasks, the same sounds raise the CoT rate in 10 of the 12 settings and accuracy in eight (Appendix~\ref{app:reach}). The 10 held-out gains keep a median 99.7\% of their development-set estimates (Appendix~\ref{app:accrule}, Table~\ref{tab:sens}).
The sound does more than undo the cost of audio input: in 6 of the 10 settings it lifts the CoT rate above the text-only level and in one it returns it there, and four of the seven accuracy gains end above the text-only accuracy (Appendix~\ref{app:silence}).
One global sound per prompt, selected for all its models, also raises the CoT rate under Holm, by 60\% (P1) and 62\% (P2) of the gain of the model-specific sounds on the same items (Appendix~\ref{app:global}).

\subsection{Accuracy follows the reasoning switch}\label{sec:res-acc}
The CoT-selected sound raises accuracy over silence in 7 of the 12 settings, by 2.67 to 7.00 points (Holm; Figure~\ref{fig:main}b), and falls significantly in none. All seven gains hold with both the rule-based parser and the LLM extractor. The gain lies in the items the sound switches into reasoning: in 6 of the 7 settings, they carry 85.4\% to 107.1\% of it (above 100\% where the other items lose accuracy), and 60.0\% in Gemma-4-E4B under P2, whose CoT-rate gain is not significant.
Per point of CoT rate, the sound gains more accuracy than the text CoT instruction in 6 of the 10 settings with a CoT-rate gain (significantly in 5, see Appendix~\ref{app:accmode}).

\subsection{Robustness, transfer and specificity}\label{sec:res-robust}
\begin{table}[h]
\centering
\setlength{\tabcolsep}{4pt}
\resizebox{\ifdim\width>\linewidth\linewidth\else\width\fi}{!}{%
\small
\begin{tabular}{llrr}
\toprule
Check & Criterion & Holds & Relative \\
 & & & effect (\%) \\
\midrule
Noise floor ($-$60\,dBFS) & Interval $>$ 0 & 10 / 10 & 101.9 \\
Second judge & Same sign & 10 / 10 & 100.0 \\
Strict CoT label & Holm & 10 / 10 & 99.8 \\
Sampling ($T=0.7$, $\times$4) & Interval $>$ 0 & 3 / 3 & 95.0 \\
Margin over class draws & Interval $>$ 0 & 10 / 10 & 70.3 \\
\bottomrule
\end{tabular}%
}
\caption{Robustness of the CoT-rate gain of the CoT-selected sounds on the same held-out items. Holds: settings, of those with a significant gain, whose gain meets the criterion (95\% intervals); Relative effect: median share of the reference gain kept (Appendix~\ref{app:checks}).}\label{tab:robust}
\end{table}
\paragraph{Robustness.} The gain holds under every check of Table~\ref{tab:robust}, from a $-$60\,dBFS noise floor in place of digital silence to random draws from the sound's own class. Under each of 11 stricter threshold sets of the eligibility criterion, every rejected CoT-rate hypothesis stays rejected whenever its model still meets the criterion (Appendix~\ref{app:gate0sens}). None of the selected sounds carries speech that a voice-activity detector (VAD) \cite{silero2024vad} or Audio Flamingo 3 detects, and time reversal, which renders speech largely unintelligible, keeps a significant gain in all three settings tested (Appendix~\ref{app:specific}).

\begin{table}[h]
\centering
\setlength{\tabcolsep}{4pt}
\resizebox{\ifdim\width>\linewidth\linewidth\else\width\fi}{!}{%
\small
\begin{tabular}{lrrrr}
\toprule
 & \multicolumn{2}{c}{Settings up / down} & \multicolumn{2}{c}{$\Delta$CoT} \\
\cmidrule(lr){2-3}\cmidrule(lr){4-5}
Scope & CoT & Acc & Mean & Largest \\
\midrule
Other BBH subtasks & 7 / 0 & 5 / 2 & +1.98 & +8.87 \\
Coin flip & 6 / 2 & 4 / 2 & +12.02 & +40.56 \\
MMLU-Pro STEM & 7 / 2 & 3 / 1 & +3.08 & +10.73 \\
ProofWriter & 3 / 3 & 2 / 0 & +2.60 & +27.50 \\
AQuA-RAT & 4 / 0 & 2 / 0 & +5.87 & +23.23 \\
GSM8K & 8 / 1 & 7 / 1 & +4.56 & +21.00 \\
\bottomrule
\end{tabular}%
}
\caption{Reach of the CoT-rate gain beyond the eligible subtasks, under the two prompts: settings whose CoT rate and accuracy rise / fall (95\% interval), of 12 (AQuA-RAT: 10; without Gemma-4-12B, at ceiling), and the mean and largest change in CoT rate (points); per setting: Appendix~\ref{app:reach}, Table~\ref{tab:transfer}.}\label{tab:reach}
\end{table}

\paragraph{Cross-dataset transfer.} As shown in Table~\ref{tab:reach}, the sounds selected on BBH also raise accuracy in more settings than they lower it on all five transfer sets, and the CoT rate on four, most clearly on GSM8K, where in Qwen3-Omni under P1 the sound lifts the CoT rate from 77.94\% to 98.94\% and accuracy from 89.54\% to 95.15\%.

\paragraph{Prompt and position specificity.} 
Under the seven prompts of the suite it was not selected for, the CoT-selected sound still raises the CoT rate more than twice as often as it lowers it (42 against 19 of 84 sound--prompt pairs), consistent with the sensitivity of text-only models to prompt formatting \cite{ICLR2024_6c0e99d7}. We also test placed after the question instead of before it, the sounds of all three settings tested lower the CoT rate (Appendix~\ref{app:specific}).

\section{How the sound steers reasoning}\label{sec:explain}
\subsection{The sound decides how the response opens}\label{sec:explain-open}
In 7 of the 10 CoT-rate gains, a change of the response's first word carries at least 80\% of the gain (Appendix~\ref{app:firsttok}); in Gemma-4-12B under P2, the gain lies after an unchanged first word.
Swapping the first response token tests this in 10 settings. We prefill the first token of the silence response into the run with the sound, and the first token of the sound response into the silence run, and let the model continue. In 7 of the 8 CoT-rate gains covered, the first response token carries most of the effect and the rest of the response follows: in six, swapping the token removes and induces 98.5\% to 102.0\% of the sound's effect, and in Voxtral-Small under P2 69.7\% and 88.4\%.

\begin{figure}[h]
\centering
\includegraphics[width=\columnwidth]{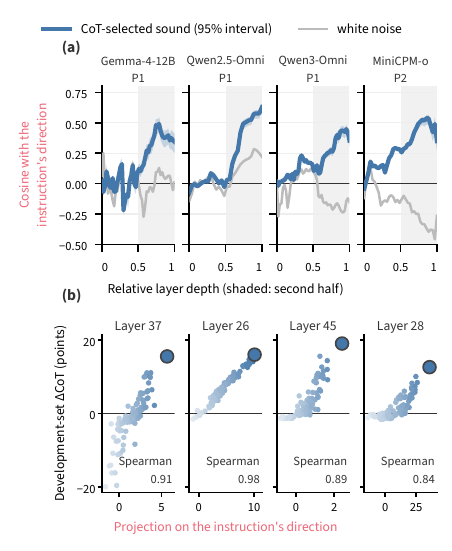}
\caption{Hidden-state shifts relative to the text CoT instruction's direction. (a) Cosine per decoder layer between the instruction's direction and the shift that the CoT-selected sound and white noise cause relative to silence, in the four steered settings. (b) Each of the 96 candidate sounds' projection on the instruction's direction at the chosen layer against its development-set CoT-rate gain over silence; large dot: the CoT-selected sound. All ten settings: Appendix~\ref{app:states}, Table~\ref{tab:states}.}\label{fig:states_main}

\end{figure}

\subsection{The sound resembles the instruction's direction}\label{sec:explain-states}
\paragraph{Alignment.} The sound acts before the first token is generated. For 10 settings of seven models, we read the residual stream at the last prompt position on 200 held-out items, split into halves A and B. The text CoT instruction defines a direction, the mean state under silence with the instruction minus the mean state under silence on half A; on half B we measure how far the sound's shift from silence points along it. In the five of these settings with the largest CoT-rate gains, Gemma-4-12B, Qwen2.5-Omni and Qwen3-Omni under P1 and MiniCPM-o and Voxtral-Small under P2, the sound moves the state along the instruction's direction in all but at most one layer of the second half of the network (mean cosine 0.283 to 0.517), further than white noise (Figure~\ref{fig:states_main}a, the four of them we also steer); random draws from the sound's class align only where they also raise the CoT rate (Appendix~\ref{app:states}). The alignment belongs to the content of the instruction: it holds for the content direction, the instruction's direction minus the direction of a length-matched reading instruction (the reading direction), and for the part of the instruction's direction orthogonal to the text-only direction, the way from silence back to text-only input, in every second-half layer of the five settings, so the sound does more than undo the effect of audio input.

\paragraph{Ranking.} Forward passes alone rank the candidates: at the layer chosen on half A, the size of a sound's projection on the instruction's direction orders the 96 sounds by their development-set CoT-rate gain in the five settings (Spearman 0.837 to 0.981; Figure~\ref{fig:states_main}b). In the other five settings, the gain is not significant, lies after the first word or comes largely from the sound's class, or the hidden-state run does not reproduce the responses' first tokens (Phi-4-MM) (Appendix~\ref{app:states}). 

\begin{table}[h]
\centering
\setlength{\tabcolsep}{4pt}
\resizebox{\ifdim\width>\linewidth\linewidth\else\width\fi}{!}{%
\small
\begin{tabular}{lrrrrr}
\toprule
 & \multicolumn{2}{c}{Silence +} & \multicolumn{3}{c}{Sound $-$} \\
\cmidrule(lr){2-3}\cmidrule(lr){4-6}
Setting & Instr. & Control & Instr. & Along & Orth. \\
\midrule
Gemma-4-12B P1 & 97--100 & 14 & 93--105 & 55--67 & $-$6 to 9 \\
Qwen2.5-Omni P1 & 65--75 & 44 & 79--101 & 60 & 13--20 \\
Qwen3-Omni P1 & 49--59 & 0 & 72--88 & 26--35 & 15--28 \\
MiniCPM-o P2 & 27--38 & 0 & 38--56 & 17--31 & 17--24 \\
\bottomrule
\end{tabular}%
}
\caption{Steering in the four steered settings: share of the sound's CoT-rate gain (\%, lowest to highest over three layers; above 100: more than the sound's gain) induced by adding a vector to silence (Silence +) or removed by subtracting it from the sound condition (Sound $-$), at the last prompt position and every generated position. Instr.: the text CoT instruction's direction, scaled to the norm of the sound's shift; Control: the largest share of the three control shifts; Along, Orth.: the parts of the sound's shift along and orthogonal to the instruction's direction. Per layer, the sound's own shift and accuracy: Appendix~\ref{app:steer}, Table~\ref{tab:steer}.}\label{tab:steer_main}
\end{table}

\paragraph{Steering.} The direction acts causally, and it is the instruction's (Table~\ref{tab:steer_main}). Added to the residual stream under silence at the last prompt position and every generated position, at one of three late layers, scaled to the norm of the sound's shift, the instruction's direction induces the sound's CoT-rate gain on 100 held-out items, in full in Gemma-4-12B and at least as much as the sound's own shift in every setting; subtracted from the sound condition, it removes most of the gain in the three P1 settings. Of the controls, only white noise in Qwen2.5-Omni raises the CoT rate significantly. Added at the last prompt position alone, before the first response token, the sound's own shift induces about as much as at every position in three of the four settings (Appendix~\ref{app:steer}). In the four settings the sound's effect runs along this direction
and the first response token carries it out.

\begin{figure*}[t]
\centering
\includegraphics[width=\textwidth]{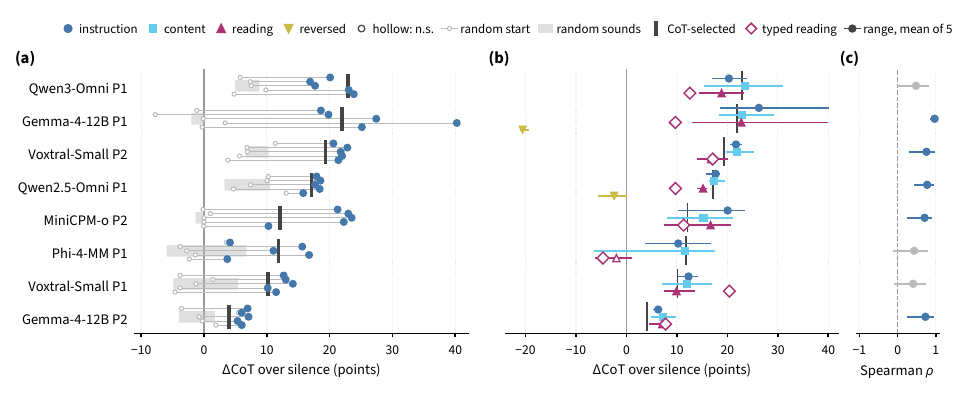}

\caption{Direction-guided search per setting. Rows: the eight settings with a significant gain of the CoT-selected sound; CoT-rate change over silence on the held-out items. (a) Each search's random starting sound (open gray dot) and best sound (blue; filled: significant under Holm's correction over the five searches of a setting, hollow: n.s.), the range of five further random sounds of the search space (gray band) and the CoT-selected sound (bar). (b) Range and mean of the five searched sounds per target direction (filled: at least three of the five significant under Holm's correction, hollow otherwise), the length-matched reading instruction typed under silence (hollow diamond) and the CoT-selected sound (bar); the text CoT instruction raises the CoT rate by 58.24 to 98.72 points (off axis). (c) Spearman correlation between the search score (Eq.~\eqref{eq:score}) and the held-out CoT-rate change over the scored sounds, with 95\% interval (blue: above zero). All ten settings: Appendix~\ref{app:searchproc}, Table~\ref{tab:search}.}\label{fig:search}

\end{figure*}

\section{Designing a sound from the direction}\label{sec:search}
Having observed that reasoning-eliciting sounds steer the models by moving the hidden state along the instruction's direction, we anticipate that the direction could suffice to design such a sound. Which sounds work differs between models. A model's development-set profile (the CoT-rate gains of the 96 candidates) is stable (median split-half reliability 0.974), yet two models under the same prompt correlate at $-$0.037 on average after correction for attenuation, and one model under its two prompts, with the same audio encoder, at 0.164; the best class is one of eight over the 12 settings (Appendix~\ref{app:profiles}). 

\paragraph{Search.} A sound $x$ is scored by forward passes alone,
\begin{equation}
s(x)=\frac{1}{|\mathcal{L}|}\sum_{\ell\in\mathcal{L}}\frac{\big(\bar h_\ell(x)-\bar h_\ell(\varnothing)\big)^{\top}\hat d_\ell-\mu_\ell}{\sigma_\ell},
\label{eq:score}
\end{equation}
where $\bar h_\ell(x)$ is the residual state at the last prompt position in layer $\ell$, averaged over 100 development items with $x$ before the question, $\varnothing$ is silence, $\hat d_\ell$ the unit direction of the text CoT instruction, defined as in \S\ref{sec:explain-states} but on these items, $\mu_\ell$ and $\sigma_\ell$ the mean and standard deviation of the 96 candidates' projections, and $\mathcal{L}$ the second half of the layers. The sounds are 1\,s mixtures of a modulated harmonic tone and a modulated noise band (11 parameters). CMA-ES \cite{6790628}, a gradient-free evolution strategy, maximizes $s$ over 30 iterations of 16 sounds; a sound with detectable speech receives a penalty score (Appendix~\ref{app:searchproc}, Algorithm~\ref{alg:search}). The search requires no response, no CoT label and no held-out item, and it selects no candidate: the 96 candidates enter only as the scale of the score. We run five independent searches from random starting sounds in each of the ten settings of \S\ref{sec:explain-states} and test each search's best sound, the highest-scoring sound it evaluated, against silence on the held-out items, with Holm's correction over the five searches of a setting.

\paragraph{Result.} Every search succeeds in each of the eight of the ten settings where the CoT-selected sound raises the CoT rate significantly (\S\ref{sec:res-cir}; 40 of 40, by 3.71 to 40.23 points; Figure~\ref{fig:search}a), and accuracy rises with 24 of the 25 searched sounds in the five of these settings where it rises with the CoT-selected sound. In six of the eight settings, the mean of the five searched sounds exceeds the CoT-selected sound on the same items by 0.55 to 7.97 points, each with a 95\% interval above zero. The direction guides the search even where \S\ref{sec:explain-states} does not account for the CoT-selected sound. The searched sounds raise the CoT rate in all 15 searches of Gemma-4-12B under P2, whose sound does not align with the instruction's direction in any layer, Voxtral-Small under P1, whose sound aligns no further than white noise, and Phi-4-MM, whose hidden-state run misses most first tokens of its responses. The search also agrees with the screen on where a sound can act, raising the CoT rate in 1 of 10 searches in Gemma-4-E4B and Qwen2.5-Omni under P2, where the CoT-selected sound has no significant gain (Appendix~\ref{app:searchproc}, Table~\ref{tab:search}). Beyond the best sounds, the score orders the held-out gains of the 16 to 23 sounds scored and tested in each of the eight settings (mean Spearman 0.656 [0.494, 0.755]; Figure~\ref{fig:search}c). The center and width of the noise band carry most of the score in six of the eight settings, and the five searches agree on the band in Qwen3-Omni and in Voxtral-Small under both prompts (Appendix~\ref{app:searchctl}, Figure~\ref{fig:searched}).

\paragraph{The direction, not the search, sets the effect.} Of the 40 searched sounds, 38 exceed the random sound their search started from, and the five searched sounds of a setting exceed five further random sounds of the space by 8.48 to 27.17 points (Figure~\ref{fig:search}a). The same search toward another direction finds sounds with that direction's effect (Figure~\ref{fig:search}b). Toward the reading direction, the searched sounds follow that instruction's own effect in sign, which in Phi-4-MM is to lower the CoT rate. The reasoning content of the instruction suffices: toward the content direction (\S\ref{sec:explain-states}), the searched sounds raise the CoT rate in all eight settings (39 of 40 searches), within 4.75 points of the instruction-direction sounds. Reversed, the search switches reasoning off: it lowers the CoT rate from 21.19\% to between 0.00\% and 1.94\% in Gemma-4-12B under P1 and by up to 5.72 points in Qwen2.5-Omni under P1, where the candidate with the lowest score has no effect. No searched sound contains a VAD speech segment, and Audio Flamingo 3 hears no speech in 147 of the 150 sounds searched across all directions (Appendix~\ref{app:searchctl}).

\section{Conclusion}\label{sec:conclusion}
In this study, we demonstrated that unrelated non-speech audio in LALMs is not only a source of degradation or adversarial fragility, but can also steer explicit reasoning in both directions. Although effective sounds are model-specific, their influence converges on a causally active late-layer direction partly shared with textual CoT instructions. Leveraging this geometry to guide gradient-free sound synthesis directly from forward passes reliably yields sounds that elicit CoT, or suppress it when the objective is reversed. 
Together, these findings show that current audio-language alignment couples non-linguistic acoustic inputs directly to reasoning decisions at the final prompt position, before the first response token is emitted. 
Understanding how audio front-ends project audio signals onto these residual-stream directions, extending the analysis to arbitrary-length audio or naturalistic acoustic settings, and learning to regulate this pathway during training or inference offer direct next steps toward more controllable and reliable multimodal reasoning models.

\newpage

\section*{Limitations}\label{sec:limits}
Our evidence comes from BBH text questions under two prompts with greedy decoding, with coin flip, MMLU-Pro STEM, ProofWriter, AQuA-RAT and GSM8K as transfer sets; how the audio channel shapes reasoning in open-ended generation and for spoken questions is a question for further work. Sounds are selected for each model, prompt and audio position, and their effect is specific to that pairing: under the other prompts of the suite its sign varies, and placed after the question the sounds lower the CoT rate (\S\ref{sec:res-robust}). We select 1\,s signals from 96 synthetic candidates (four of them tested from 0.25 to 3\,s, Appendix~\ref{app:specific}, Table~\ref{tab:duration}); longer and structured audio, such as music, may act differently. Reasoning is measured as CoT written in the response before its answer and labeled by an LLM judge, validated against two human annotators and a second judge from a different model family than the CoT judge, and answers are read by an LLM extractor, validated against adjudicated responses. The internal account covers 10 model--prompt settings of seven models for the hidden-state direction, nine of them with first tokens that the hidden-state run reproduces, four settings for steering and ten for the direction-guided search, which needs the model's hidden states; it identifies a shared direction rather than a circuit.

\section*{Ethical Considerations}
Sounds that change when a model reasons could also be used to suppress its reasoning: audio input alone lowers reasoning in 9 of the 12 settings we test, and a sound could be selected to do so deliberately. The direction-guided search can also be reversed to find such sounds, and it needs access to the model's hidden states; with the text CoT instruction in the prompt, the reversed search changes the CoT rate little (Appendix~\ref{app:searchctl}). Unlike adversarial audio attacks \cite{11573415}, our sounds are non-speech signals, selected by measurement from a fixed set of synthetic candidates or found by a gradient-free search along an internal direction, rather than by gradient-based optimization, and for whether a response reasons, not toward a target output text. The candidate set and the selection procedure make this sensitivity measurable, so that it can be monitored or gated \cite{sun2026selectivelisteningmechanismguidedcontrol}. LLM judges label reasoning and extract answers; two human annotators labeled model responses to validate them (\S\ref{sec:measure}).

\section*{Acknowledgments}
This work was supported by the National Science Foundation (NSF) under CAREER Award IIS-2533652, and in part by the National Research Foundation, Singapore, and the Ministry of Digital Development and Information under its Singapore Global AI Visiting Professorship (AIVP-2026-010). Any opinions, findings and conclusions or recommendations expressed in this material are those of the author(s) and do not reflect the views of National Research Foundation, Singapore and the Ministry of Digital Development and Information. Xiutian Zhao is supported by the Amazon AI PhD Fellowship.

\bibliography{models,proceedings,preprints,datasets}

@InProceedings{pmlr-v202-radford23a,
  title = 	 {Robust Speech Recognition via Large-Scale Weak Supervision},
  author =       {Radford, Alec and Kim, Jong Wook and Xu, Tao and Brockman, Greg and Mcleavey, Christine and Sutskever, Ilya},
  booktitle = 	 {Proceedings of the 40th International Conference on Machine Learning},
  pages = 	 {28492--28518},
  year = 	 {2023},
  editor = 	 {Krause, Andreas and Brunskill, Emma and Cho, Kyunghyun and Engelhardt, Barbara and Sabato, Sivan and Scarlett, Jonathan},
  volume = 	 {202},
  series = 	 {Proceedings of Machine Learning Research},
  month = 	 {23--29 Jul},
  publisher =    {PMLR},
  url = 	 {https://proceedings.mlr.press/v202/radford23a.html}
}

@inproceedings{suzgun-etal-2023-challenging,
    title = "Challenging {BIG}-Bench Tasks and Whether Chain-of-Thought Can Solve Them",
    author = {Suzgun, Mirac  and
      Scales, Nathan  and
      Sch{\"a}rli, Nathanael  and
      Gehrmann, Sebastian  and
      Tay, Yi  and
      Chung, Hyung Won  and
      Chowdhery, Aakanksha  and
      Le, Quoc  and
      Chi, Ed  and
      Zhou, Denny  and
      Wei, Jason},
    editor = "Rogers, Anna  and
      Boyd-Graber, Jordan  and
      Okazaki, Naoaki",
    booktitle = "Findings of the {A}ssociation for {C}omputational {L}inguistics: {ACL} 2023",
    month = jul,
    year = "2023",
    address = "Toronto, Canada",
    publisher = "Association for Computational Linguistics",
    url = "https://aclanthology.org/2023.findings-acl.824/",
    doi = "10.18653/v1/2023.findings-acl.824",
    pages = "13003--13051"
}

@inproceedings{NEURIPS2024_ad236edc,
 author = {Wang, Yubo and Ma, Xueguang and Zhang, Ge and Ni, Yuansheng and Chandra, Abhranil and Guo, Shiguang and Ren, Weiming and Arulraj, Aaran and He, Xuan and Jiang, Ziyan and Li, Tianle and Ku, Max and Wang, Kai and Zhuang, Alex and Fan, Rongqi and Yue, Xiang and Chen, Wenhu},
 booktitle = {Advances in Neural Information Processing Systems},
 doi = {10.52202/079017-3018},
 editor = {A. Globerson and L. Mackey and D. Belgrave and A. Fan and U. Paquet and J. Tomczak and C. Zhang},
 pages = {95266--95290},
 publisher = {Curran Associates, Inc.},
 title = {{MMLU-Pro}: A More Robust and Challenging Multi-Task Language Understanding Benchmark},
 url = {https://proceedings.neurips.cc/paper_files/paper/2024/file/ad236edc564f3e3156e1b2feafb99a24-Paper-Datasets_and_Benchmarks_Track.pdf},
 volume = {37},
 year = {2024}
}

@inproceedings{tafjord-etal-2021-proofwriter,
    title = "{P}roof{W}riter: Generating Implications, Proofs, and Abductive Statements over Natural Language",
    author = "Tafjord, Oyvind  and
      Dalvi, Bhavana  and
      Clark, Peter",
    editor = "Zong, Chengqing  and
      Xia, Fei  and
      Li, Wenjie  and
      Navigli, Roberto",
    booktitle = "Findings of the {A}ssociation for {C}omputational {L}inguistics: {ACL}-{IJCNLP} 2021",
    month = aug,
    year = "2021",
    address = "Online",
    publisher = "Association for Computational Linguistics",
    url = "https://aclanthology.org/2021.findings-acl.317/",
    doi = "10.18653/v1/2021.findings-acl.317",
    pages = "3621--3634"
}

@inproceedings{ling-etal-2017-program,
    title = "Program Induction by Rationale Generation: Learning to Solve and Explain Algebraic Word Problems",
    author = "Ling, Wang  and
      Yogatama, Dani  and
      Dyer, Chris  and
      Blunsom, Phil",
    editor = "Barzilay, Regina  and
      Kan, Min-Yen",
    booktitle = "Proceedings of the 55th Annual Meeting of the {A}ssociation for {C}omputational {L}inguistics (Volume 1: Long Papers)",
    month = jul,
    year = "2017",
    address = "Vancouver, Canada",
    publisher = "Association for Computational Linguistics",
    url = "https://aclanthology.org/P17-1015/",
    doi = "10.18653/v1/P17-1015",
    pages = "158--167"
}

@misc{goel2025audioflamingo3advancing,
      title={{Audio Flamingo} 3: Advancing Audio Intelligence with Fully Open Large Audio Language Models}, 
      author={Arushi Goel and Sreyan Ghosh and Jaehyeon Kim and Sonal Kumar and Zhifeng Kong and Lee, Sang-gil and Chao-Han Huck Yang and Ramani Duraiswami and Dinesh Manocha and Rafael Valle and Bryan Catanzaro},
      year={2025},
      eprint={2507.08128},
      archivePrefix={arXiv},
      primaryClass={cs.SD},
      url={https://arxiv.org/abs/2507.08128}, 
}

@misc{gemmateam2026gemma4,
      title={Gemma 4 Technical Report}, 
      author={{Gemma Team}},
      year={2026},
      eprint={2607.02770},
      archivePrefix={arXiv},
      primaryClass={cs.CL},
      url={https://arxiv.org/abs/2607.02770}, 
}

@misc{kimiteam2025kimiaudiotechnicalreport,
      title={{Kimi-Audio} Technical Report}, 
      author={KimiTeam},
      year={2025},
      eprint={2504.18425},
      archivePrefix={arXiv},
      primaryClass={eess.AS},
      url={https://arxiv.org/abs/2504.18425}, 
}

@misc{cui2026minicpmo45realtimefullduplex,
      title={{MiniCPM-o} 4.5: Towards Real-Time Full-Duplex Omni-Modal Interaction}, 
      author={Junbo Cui and Bokai Xu and Chongyi Wang and Tianyu Yu and Weiyue Sun and Yingjing Xu and Tianran Wang and Zhihui He and Wenshuo Ma and Tianchi Cai and Jiancheng Gui and Luoyuan Zhang and Xian Sun and Fuwei Huang and Moye Chen and Zhuo Lin and Hanyu Liu and Qingxin Gui and Qingzhe Han and Yuyang Wen and Huiping Liu and Rongkang Wang and Yaqi Zhang and Hongliang Wei and Chi Chen and You Li and Kechen Fang and Jie Zhou and Yuxuan Li and Guoyang Zeng and Chaojun Xiao and Yankai Lin and Xu Han and Maosong Sun and Zhiyuan Liu and Yuan Yao},
      year={2026},
      eprint={2604.27393},
      archivePrefix={arXiv},
      primaryClass={cs.CL},
      url={https://arxiv.org/abs/2604.27393}, 
}

@misc{xu2025qwen25omnitechnicalreport,
      title={{Qwen2.5-Omni} Technical Report}, 
      author={Jin Xu and Zhifang Guo and Jinzheng He and Hangrui Hu and Ting He and Shuai Bai and Keqin Chen and Jialin Wang and Yang Fan and Kai Dang and Bin Zhang and Xiong Wang and Yunfei Chu and Junyang Lin},
      year={2025},
      eprint={2503.20215},
      archivePrefix={arXiv},
      primaryClass={cs.CL},
      url={https://arxiv.org/abs/2503.20215}, 
}

@misc{yang2025qwen3technicalreport,
      title={{Qwen3} Technical Report}, 
      author={An Yang and Anfeng Li and Baosong Yang and Beichen Zhang and Binyuan Hui and Bo Zheng and Bowen Yu and Chang Gao and Chengen Huang and Chenxu Lv and Chujie Zheng and Dayiheng Liu and Fan Zhou and Fei Huang and Feng Hu and Hao Ge and Haoran Wei and Huan Lin and Jialong Tang and Jian Yang and Jianhong Tu and Jianwei Zhang and Jianxin Yang and Jiaxi Yang and Jing Zhou and Jingren Zhou and Junyang Lin and Kai Dang and Keqin Bao and Kexin Yang and Le Yu and Lianghao Deng and Mei Li and Mingfeng Xue and Mingze Li and Pei Zhang and Peng Wang and Qin Zhu and Rui Men and Ruize Gao and Shixuan Liu and Shuang Luo and Tianhao Li and Tianyi Tang and Wenbiao Yin and Xingzhang Ren and Xinyu Wang and Xinyu Zhang and Xuancheng Ren and Yang Fan and Yang Su and Yichang Zhang and Yinger Zhang and Yu Wan and Yuqiong Liu and Zekun Wang and Zeyu Cui and Zhenru Zhang and Zhipeng Zhou and Zihan Qiu},
      year={2025},
      eprint={2505.09388},
      archivePrefix={arXiv},
      primaryClass={cs.CL},
      url={https://arxiv.org/abs/2505.09388}, 
}

@misc{xu2025qwen3omnitechnicalreport,
      title={{Qwen3-Omni} Technical Report}, 
      author={Jin Xu and Zhifang Guo and Hangrui Hu and Yunfei Chu and Xiong Wang and Jinzheng He and Yuxuan Wang and Xian Shi and Ting He and Xinfa Zhu and Yuanjun Lv and Yongqi Wang and Dake Guo and He Wang and Linhan Ma and Pei Zhang and Xinyu Zhang and Hongkun Hao and Zishan Guo and Baosong Yang and Bin Zhang and Ziyang Ma and Xipin Wei and Shuai Bai and Keqin Chen and Xuejing Liu and Peng Wang and Mingkun Yang and Dayiheng Liu and Xingzhang Ren and Bo Zheng and Rui Men and Fan Zhou and Bowen Yu and Jianxin Yang and Le Yu and Jingren Zhou and Junyang Lin},
      year={2025},
      eprint={2509.17765},
      archivePrefix={arXiv},
      primaryClass={cs.CL},
      url={https://arxiv.org/abs/2509.17765}, 
}

@misc{liu2025voxtral,
      title={Voxtral}, 
      author={Alexander H. Liu and Andy Ehrenberg and Andy Lo and Clément Denoix and Corentin Barreau and Guillaume Lample and Jean-Malo Delignon and Khyathi Raghavi Chandu and Patrick von Platen and Pavankumar Reddy Muddireddy and Sanchit Gandhi and Soham Ghosh and Srijan Mishra and Thomas Foubert and Abhinav Rastogi and Adam Yang and Albert Q. Jiang and Alexandre Sablayrolles and Amélie Héliou and Amélie Martin and Anmol Agarwal and Antoine Roux and Arthur Darcet and Arthur Mensch and Baptiste Bout and Baptiste Rozière and Baudouin De Monicault and Chris Bamford and Christian Wallenwein and Christophe Renaudin and Clémence Lanfranchi and Darius Dabert and Devendra Singh Chaplot and Devon Mizelle and Diego de las Casas and Elliot Chane-Sane and Emilien Fugier and Emma Bou Hanna and Gabrielle Berrada and Gauthier Delerce and Gauthier Guinet and Georgii Novikov and Guillaume Martin and Himanshu Jaju and Jan Ludziejewski and Jason Rute and Jean-Hadrien Chabran and Jessica Chudnovsky and Joachim Studnia and Joep Barmentlo and Jonas Amar and Josselin Somerville Roberts and Julien Denize and Karan Saxena and Karmesh Yadav and Kartik Khandelwal and Kush Jain and Lélio Renard Lavaud and Léonard Blier and Lingxiao Zhao and Louis Martin and Lucile Saulnier and Luyu Gao and Marie Pellat and Mathilde Guillaumin and Mathis Felardos and Matthieu Dinot and Maxime Darrin and Maximilian Augustin and Mickaël Seznec and Neha Gupta and Nikhil Raghuraman and Olivier Duchenne and Patricia Wang and Patryk Saffer and Paul Jacob and Paul Wambergue and Paula Kurylowicz and Philomène Chagniot and Pierre Stock and Pravesh Agrawal and Rémi Delacourt and Romain Sauvestre and Roman Soletskyi and Sagar Vaze and Sandeep Subramanian and Saurabh Garg and Shashwat Dalal and Siddharth Gandhi and Sumukh Aithal and Szymon Antoniak and Teven Le Scao and Thibault Schueller and Thibaut Lavril and Thomas Robert and Thomas Wang and Timothée Lacroix and Tom Bewley and Valeriia Nemychnikova and Victor Paltz and Virgile Richard and Wen-Ding Li and William Marshall and Xuanyu Zhang and Yihan Wan and Yunhao Tang},
      year={2025},
      eprint={2507.13264},
      archivePrefix={arXiv},
      primaryClass={cs.SD},
      url={https://arxiv.org/abs/2507.13264}, 
}

@misc{yang2026mossaudiotechnicalreport,
      title={{MOSS-Audio} Technical Report}, 
      author={Chen Yang and Chufan Yu and Hanfu Chen and Jie Zhu and Jingqi Chen and Ke Chen and Wenxuan Wang and Yang Wang and Yaozhou Jiang and Yi Jiang and Zhengyuan Lin and Ziqi Chen and Zhaoye Fei and Chenghao Liu and Donghua Yu and Jun Zhan and Kang Yu and Kexin Huang and Liwei Fan and Mingshu Chen and Qinyuan Cheng and Ruixiao Li and Shimin Li and Songlin Wang and Xingjian Zhao and Yang Gao and Yitian Gong and Yiyang Zhang and Zhe Xu and Xipeng Qiu},
      year={2026},
      eprint={2606.01802},
      archivePrefix={arXiv},
      primaryClass={cs.SD},
      url={https://arxiv.org/abs/2606.01802}, 
}

@misc{microsoft2025phi4minitechnicalreportcompact,
      title={{Phi-4-Mini} Technical Report: Compact yet Powerful Multimodal Language Models via Mixture-of-{LoRA}s}, 
      author={Microsoft and Abdelrahman Abouelenin and Atabak Ashfaq and Adam Atkinson and Hany Awadalla and Nguyen Bach and Jianmin Bao and Alon Benhaim and Martin Cai and Vishrav Chaudhary and Congcong Chen and Dong Chen and Dongdong Chen and Junkun Chen and Weizhu Chen and Yen-Chun Chen and Chen, Yi-ling and Qi Dai and Xiyang Dai and Ruchao Fan and Mei Gao and Min Gao and Amit Garg and Abhishek Goswami and Junheng Hao and Amr Hendy and Yuxuan Hu and Xin Jin and Mahmoud Khademi and Dongwoo Kim and Young Jin Kim and Gina Lee and Jinyu Li and Yunsheng Li and Chen Liang and Xihui Lin and Zeqi Lin and Mengchen Liu and Yang Liu and Gilsinia Lopez and Chong Luo and Piyush Madan and Vadim Mazalov and Arindam Mitra and Ali Mousavi and Anh Nguyen and Jing Pan and Daniel Perez-Becker and Jacob Platin and Thomas Portet and Kai Qiu and Bo Ren and Liliang Ren and Sambuddha Roy and Ning Shang and Yelong Shen and Saksham Singhal and Subhojit Som and Xia Song and Tetyana Sych and Praneetha Vaddamanu and Shuohang Wang and Yiming Wang and Zhenghao Wang and Haibin Wu and Haoran Xu and Weijian Xu and Yifan Yang and Ziyi Yang and Donghan Yu and Ishmam Zabir and Jianwen Zhang and Li Lyna Zhang and Yunan Zhang and Xiren Zhou},
      year={2025},
      eprint={2503.01743},
      archivePrefix={arXiv},
      primaryClass={cs.CL},
      url={https://arxiv.org/abs/2503.01743}, 
}

@misc{lanham2023measuringfaithfulnesschainofthoughtreasoning,
      title={Measuring Faithfulness in Chain-of-Thought Reasoning}, 
      author={Tamera Lanham and Anna Chen and Ansh Radhakrishnan and Benoit Steiner and Carson Denison and Danny Hernandez and Dustin Li and Esin Durmus and Evan Hubinger and Jackson Kernion and Kamil{\.e} Luko{\v{s}}i{\={u}}t{\.e} and Karina Nguyen and Newton Cheng and Nicholas Joseph and Nicholas Schiefer and Oliver Rausch and Robin Larson and Sam McCandlish and Sandipan Kundu and Saurav Kadavath and Shannon Yang and Thomas Henighan and Timothy Maxwell and Timothy Telleen-Lawton and Tristan Hume and Zac Hatfield-Dodds and Jared Kaplan and Jan Brauner and Samuel R. Bowman and Ethan Perez},
      year={2023},
      eprint={2307.13702},
      archivePrefix={arXiv},
      primaryClass={cs.AI},
      url={https://arxiv.org/abs/2307.13702}, 
}

@misc{turner2023steeringlanguagemodelsactivation,
      title={Steering Language Models With Activation Engineering}, 
      author={Alexander Matt Turner and Lisa Thiergart and Gavin Leech and David Udell and Juan J. Vazquez and Ulisse Mini and Monte MacDiarmid},
      year={2023},
      eprint={2308.10248},
      archivePrefix={arXiv},
      primaryClass={cs.CL},
      url={https://arxiv.org/abs/2308.10248}, 
}

@misc{zou2023representationengineeringtopdownapproach,
      title={Representation Engineering: A Top-Down Approach to {AI} Transparency}, 
      author={Andy Zou and Long Phan and Sarah Chen and James Campbell and Phillip Guo and Richard Ren and Alexander Pan and Xuwang Yin and Mantas Mazeika and Ann-Kathrin Dombrowski and Shashwat Goel and Nathaniel Li and Michael J. Byun and Zifan Wang and Alex Mallen and Steven Basart and Sanmi Koyejo and Dawn Song and Matt Fredrikson and J. Zico Kolter and Dan Hendrycks},
      year={2023},
      eprint={2310.01405},
      archivePrefix={arXiv},
      primaryClass={cs.LG},
      url={https://arxiv.org/abs/2310.01405}, 
}

@misc{sun2026selectivelisteningmechanismguidedcontrol,
      title={Selective Listening: Mechanism-Guided Control of Audio Influence in Large Audio-Language Models}, 
      author={Yulin Sun and Zijian Gao and Cheng Yang and Dawei Feng and Xinwang Liu and Kele Xu and Yong Dou},
      year={2026},
      eprint={2610.11196},
      archivePrefix={arXiv},
      primaryClass={cs.SD},
      url={https://arxiv.org/abs/2610.11196}, 
}

@misc{sun2026readingthinkingunderstandingbridging,
      title={Reading, Not Thinking: Understanding and Bridging the Modality Gap When Text Becomes Pixels in Multimodal {LLMs}}, 
      author={Kaiser Sun and Xiaochuang Yuan and Hongjun Liu and Chen Zhao and Cheng Zhang and Mark Dredze and Fan Bai},
      year={2026},
      eprint={2603.09095},
      archivePrefix={arXiv},
      primaryClass={cs.CL},
      url={https://arxiv.org/abs/2603.09095}, 
}

@misc{gupta2025ibadinterpretingstealthy,
      title={``{I} am bad'': Interpreting Stealthy, Universal and Robust Audio Jailbreaks in Audio-Language Models}, 
      author={Isha Gupta and David Khachaturov and Robert Mullins},
      year={2025},
      eprint={2502.00718},
      archivePrefix={arXiv},
      primaryClass={cs.LG},
      url={https://arxiv.org/abs/2502.00718}, 
}

@misc{vandeventer2026tokensmatterunderstandingchainofthought,
      title={The First Few Tokens Matter: Understanding Chain-of-Thought Controllability}, 
      author={{Van Deventer}, Hugh and Dmitrii Troitskii and Laura Ruis},
      year={2026},
      eprint={2610.40939},
      archivePrefix={arXiv},
      primaryClass={cs.AI},
      url={https://arxiv.org/abs/2610.40939}, 
}

@misc{cobbe2021trainingverifierssolvemath,
      title={Training Verifiers to Solve Math Word Problems}, 
      author={Karl Cobbe and Vineet Kosaraju and Mohammad Bavarian and Mark Chen and Heewoo Jun and Lukasz Kaiser and Matthias Plappert and Jerry Tworek and Jacob Hilton and Reiichiro Nakano and Christopher Hesse and John Schulman},
      year={2021},
      eprint={2110.14168},
      archivePrefix={arXiv},
      primaryClass={cs.LG},
      url={https://arxiv.org/abs/2110.14168}, 
}

@misc{foo2026glittersaudiorethinkingtext,
      title={All That Glitters Is Not Audio: Rethinking Text Priors and Audio Reliance in Audio-Language Evaluation}, 
      author={Leonardo Haw-Yang Foo and Chih-Kai Yang and Chen-An Li and Ke-Han Lu and Lee, Hung-yi},
      year={2026},
      eprint={2604.24401},
      archivePrefix={arXiv},
      primaryClass={cs.SD},
      url={https://arxiv.org/abs/2604.24401}, 
}

@misc{silero2024vad,
  author = {{Silero Team}},
  title = {Silero {VAD}: pre-trained enterprise-grade Voice Activity Detector ({VAD}), Number Detector and Language Classifier},
  year = {2024},
  publisher = {GitHub},
  journal = {GitHub repository},
  howpublished = {\url{https://github.com/snakers4/silero-vad}}
}

@misc{venhoff2025understandingreasoningthinkinglanguage,
      title={Understanding Reasoning in Thinking Language Models via Steering Vectors}, 
      author={Constantin Venhoff and Iván Arcuschin and Philip Torr and Arthur Conmy and Neel Nanda},
      year={2025},
      eprint={2506.18167},
      archivePrefix={arXiv},
      primaryClass={cs.LG},
      url={https://arxiv.org/abs/2506.18167}, 
}

@inproceedings{rimsky-etal-2024-steering,
    title = "Steering {Llama} 2 via Contrastive Activation Addition",
    author = "Rimsky, Nina  and
      Gabrieli, Nick  and
      Schulz, Julian  and
      Tong, Meg  and
      Hubinger, Evan  and
      Turner, Alexander",
    editor = "Ku, Lun-Wei  and
      Martins, Andre  and
      Srikumar, Vivek",
    booktitle = "Proceedings of the 62nd Annual Meeting of the Association for Computational Linguistics (Volume 1: Long Papers)",
    month = aug,
    year = "2024",
    address = "Bangkok, Thailand",
    publisher = "Association for Computational Linguistics",
    url = "https://aclanthology.org/2024.acl-long.828/",
    doi = "10.18653/v1/2024.acl-long.828",
    pages = "15504--15522"
}

@inproceedings{wang-etal-2026-closing,
    title = "Closing the Modality Reasoning Gap for Speech Large Language Models",
    author = "Wang, Chaoren  and
      Lu, Heng  and
      Zhang, Xueyao  and
      Liu, Shujie  and
      Lu, Yan  and
      Li, Jinyu  and
      Wu, Zhizheng",
    editor = "Liakata, Maria  and
      Moreira, Viviane P.  and
      Zhang, Jiajun  and
      Jurgens, David",
    booktitle = "Proceedings of the 64th Annual Meeting of the {A}ssociation for {C}omputational {L}inguistics (Volume 1: Long Papers)",
    month = jul,
    year = "2026",
    address = "San Diego, California, United States",
    publisher = "Association for Computational Linguistics",
    url = "https://aclanthology.org/2026.acl-long.857/",
    doi = "10.18653/v1/2026.acl-long.857",
    pages = "18821--18835",
    ISBN = "979-8-89176-390-6"
}

@inproceedings{NEURIPS2022_9d560961,
 author = {Wei, Jason and Wang, Xuezhi and Schuurmans, Dale and Bosma, Maarten and Ichter, Brian and Xia, Fei and Chi, Ed and Le, Quoc V and Zhou, Denny},
 booktitle = {Advances in Neural Information Processing Systems},
 doi = {10.52202/068431-1800},
 editor = {S. Koyejo and S. Mohamed and A. Agarwal and D. Belgrave and K. Cho and A. Oh},
 pages = {24824--24837},
 publisher = {Curran Associates, Inc.},
 title = {Chain-of-Thought Prompting Elicits Reasoning in Large Language Models},
 url = {https://proceedings.neurips.cc/paper_files/paper/2022/file/9d5609613524ecf4f15af0f7b31abca4-Paper-Conference.pdf},
 volume = {35},
 year = {2022}
}

@inproceedings{NEURIPS2024_7a8e7fd2,
 author = {Wang, Xuezhi and Zhou, Denny},
 booktitle = {Advances in Neural Information Processing Systems},
 doi = {10.52202/079017-2123},
 editor = {A. Globerson and L. Mackey and D. Belgrave and A. Fan and U. Paquet and J. Tomczak and C. Zhang},
 pages = {66383--66409},
 publisher = {Curran Associates, Inc.},
 title = {Chain-of-Thought Reasoning Without Prompting},
 url = {https://proceedings.neurips.cc/paper_files/paper/2024/file/7a8e7fd295aa04eac4b470ae27f8785c-Paper-Conference.pdf},
 volume = {37},
 year = {2024}
}

@inproceedings{NEURIPS2022_8bb0d291,
 author = {Kojima, Takeshi and Gu, Shixiang (Shane) and Reid, Machel and Matsuo, Yutaka and Iwasawa, Yusuke},
 booktitle = {Advances in Neural Information Processing Systems},
 doi = {10.52202/068431-1613},
 editor = {S. Koyejo and S. Mohamed and A. Agarwal and D. Belgrave and K. Cho and A. Oh},
 pages = {22199--22213},
 publisher = {Curran Associates, Inc.},
 title = {Large Language Models are Zero-Shot Reasoners},
 url = {https://proceedings.neurips.cc/paper_files/paper/2022/file/8bb0d291acd4acf06ef112099c16f326-Paper-Conference.pdf},
 volume = {35},
 year = {2022}
}

@inproceedings{NEURIPS2023_ed3fea90,
 author = {Turpin, Miles and Michael, Julian and Perez, Ethan and Bowman, Samuel},
 booktitle = {Advances in Neural Information Processing Systems},
 doi = {10.52202/075280-3275},
 editor = {A. Oh and T. Naumann and A. Globerson and K. Saenko and M. Hardt and S. Levine},
 pages = {74952--74965},
 publisher = {Curran Associates, Inc.},
 title = {Language Models Don\textquotesingle t Always Say What They Think: Unfaithful Explanations in Chain-of-Thought Prompting},
 url = {https://proceedings.neurips.cc/paper_files/paper/2023/file/ed3fea9033a80fea1376299fa7863f4a-Paper-Conference.pdf},
 volume = {36},
 year = {2023}
}

@INPROCEEDINGS{11463785,
  author={Li, Chen-An and Lin, Tzu-Han and Lee, Hung-yi},
  booktitle={ICASSP 2026 - 2026 IEEE International Conference on Acoustics, Speech and Signal Processing (ICASSP)}, 
  title={When Silence Matters: The Impact of Irrelevant Audio on Text Reasoning in Large Audio-Language Models}, 
  year={2026},
  volume={},
  number={},
  pages={17757-17761},
  doi={10.1109/ICASSP55912.2026.11463785}}

@inproceedings{ma-etal-2025-universal,
    title = "Universal Acoustic Adversarial Attacks for Flexible Control of Speech-{LLM}s",
    author = "Ma, Rao  and
      Qian, Mengjie  and
      Raina, Vyas  and
      Gales, Mark  and
      Knill, Kate",
    editor = "Christodoulopoulos, Christos  and
      Chakraborty, Tanmoy  and
      Rose, Carolyn  and
      Peng, Violet",
    booktitle = "Findings of the {A}ssociation for {C}omputational {L}inguistics: {EMNLP} 2025",
    month = nov,
    year = "2025",
    address = "Suzhou, China",
    publisher = "Association for Computational Linguistics",
    url = "https://aclanthology.org/2025.findings-emnlp.990/",
    doi = "10.18653/v1/2025.findings-emnlp.990",
    pages = "18248--18262",
    ISBN = "979-8-89176-335-7"
}

@article{holm1979simple,
  title={A simple sequentially rejective multiple test procedure},
  author={Holm, Sture},
  journal={Scandinavian Journal of Statistics},
  volume={6},
  number={2},
  pages={65--70},
  year={1979},
  publisher={JSTOR}
}

@INPROCEEDINGS{11573415,
  author={Chen, Meng and Wang, Kun and Lu, Li and Zhang, Jiaheng and Zhang, Tianwei},
  booktitle={2026 IEEE Symposium on Security and Privacy (SP)}, 
  title={Hijacking Large Audio-Language Models via Context-Agnostic and Imperceptible Auditory Prompt Injection}, 
  year={2026},
  volume={},
  number={},
  pages={310-328},
  doi={10.1109/SP63933.2026.00214}}

@inproceedings{raina-etal-2024-muting,
    title = "Muting {Whisper}: A Universal Acoustic Adversarial Attack on Speech Foundation Models",
    author = "Raina, Vyas  and
      Ma, Rao  and
      McGhee, Charles  and
      Knill, Kate  and
      Gales, Mark",
    editor = "Al-Onaizan, Yaser  and
      Bansal, Mohit  and
      Chen, Yun-Nung",
    booktitle = "Proceedings of the 2024 Conference on Empirical Methods in Natural Language Processing",
    month = nov,
    year = "2024",
    address = "Miami, Florida, USA",
    publisher = "Association for Computational Linguistics",
    url = "https://aclanthology.org/2024.emnlp-main.430/",
    doi = "10.18653/v1/2024.emnlp-main.430",
    pages = "7549--7565"
}

@InProceedings{pmlr-v235-bailey24a,
  title = 	 {Image Hijacks: Adversarial Images can Control Generative Models at Runtime},
  author =       {Bailey, Luke and Ong, Euan and Russell, Stuart and Emmons, Scott},
  booktitle = 	 {Proceedings of the 41st International Conference on Machine Learning},
  pages = 	 {2443--2455},
  year = 	 {2024},
  editor = 	 {Salakhutdinov, Ruslan and Kolter, Zico and Heller, Katherine and Weller, Adrian and Oliver, Nuria and Scarlett, Jonathan and Berkenkamp, Felix},
  volume = 	 {235},
  series = 	 {Proceedings of Machine Learning Research},
  month = 	 {21--27 Jul},
  publisher =    {PMLR},
  url = 	 {https://proceedings.mlr.press/v235/bailey24a.html}
}

@inproceedings{ICLR2024_4a6a5e2e,
 author = {Gao, Kuofeng and Bai, Yang and Gu, Jindong and Xia, Shu-Tao and Torr, Philip and Li, Zhifeng and Liu, Wei},
 booktitle = {International Conference on Learning Representations},
 editor = {B. Kim and Y. Yue and S. Chaudhuri and K. Fragkiadaki and M. Khan and Y. Sun},
 pages = {17156--17182},
 title = {Inducing High Energy-Latency of Large Vision-Language Models with Verbose Images},
 url = {https://proceedings.iclr.cc/paper_files/paper/2024/file/4a6a5e2e8a27262501bda3463fcf7b21-Paper-Conference.pdf},
 volume = {2024},
 year = {2024}
}

@inproceedings{ICLR2024_76917808,
 author = {Goyal, Sachin and Ji, Ziwei and Rawat, Ankit Singh and Menon, Aditya Krishna and Kumar, Sanjiv and Nagarajan, Vaishnavh},
 booktitle = {International Conference on Learning Representations},
 editor = {B. Kim and Y. Yue and S. Chaudhuri and K. Fragkiadaki and M. Khan and Y. Sun},
 pages = {27896--27923},
 title = {Think before you speak: Training Language Models With Pause Tokens},
 url = {https://proceedings.iclr.cc/paper_files/paper/2024/file/76917808731dae9e6d62c2a7a6afb542-Paper-Conference.pdf},
 volume = {2024},
 year = {2024}
}

@inproceedings{pfau2024lets,
title={Let{\textquoteright}s Think Dot by Dot: Hidden computation in transformer language models},
author={Jacob Pfau and William Merrill and Samuel R. Bowman},
booktitle={First Conference on Language Modeling},
year={2024},
url={https://openreview.net/forum?id=NikbrdtYvG}
}

@inproceedings{ICLR2024_6c0e99d7,
 author = {Sclar, Melanie and Choi, Yejin and Tsvetkov, Yulia and Suhr, Alane},
 booktitle = {International Conference on Learning Representations},
 editor = {B. Kim and Y. Yue and S. Chaudhuri and K. Fragkiadaki and M. Khan and Y. Sun},
 pages = {25055--25083},
 title = {Quantifying Language Models{\textquotesingle} Sensitivity to Spurious Features in Prompt Design or: How {I} learned to start worrying about prompt formatting},
 url = {https://proceedings.iclr.cc/paper_files/paper/2024/file/6c0e99d736da621403018ca7b32b1a4d-Paper-Conference.pdf},
 volume = {2024},
 year = {2024}
}

@article{doi:10.1111/1467-9280.00345,
author = {William Forde Thompson and E. Glenn Schellenberg and Gabriela Husain},
title ={Arousal, Mood, and The {Mozart} Effect},
journal = {Psychological Science},
volume = {12},
number = {3},
pages = {248-251},
year = {2001},
doi = {10.1111/1467-9280.00345},
note ={PMID: 11437309},
URL = {https://doi.org/10.1111/1467-9280.00345},
eprint = {https://doi.org/10.1111/1467-9280.00345}
}

@article{slevc2009making,
title={Making psycholinguistics musical: Self-paced reading time evidence for shared processing of linguistic and musical syntax},
author={Slevc, L Robert and Rosenberg, Jason C and Patel, Aniruddh D},
journal={Psychonomic Bulletin \& Review},
volume={16},
number={2},
pages={374--381},
year={2009},
publisher={Springer},
doi = {10.3758/16.2.374},
URL = {https://doi.org/10.3758/16.2.374},
}

@article{doi:10.1177/0305735610376261,
author = {Juliane K{\"a}mpfe and Peter Sedlmeier and Frank Renkewitz},
title ={The impact of background music on adult listeners: A meta-analysis},
journal = {Psychology of Music},
volume = {39},
number = {4},
pages = {424-448},
year = {2011},
doi = {10.1177/0305735610376261},
URL = {https://doi.org/10.1177/0305735610376261},
eprint = {https://doi.org/10.1177/0305735610376261}
}

@article{https://doi.org/10.1111/j.1469-7610.2007.01749.x,
author = {S{\"o}derlund, G{\"o}ran and Sikstr{\"o}m, Sverker and Smart, Andrew},
title = {Listen to the noise: noise is beneficial for cognitive performance in {ADHD}},
journal = {Journal of Child Psychology and Psychiatry},
volume = {48},
number = {8},
pages = {840-847},
doi = {https://doi.org/10.1111/j.1469-7610.2007.01749.x},
url = {https://acamh.onlinelibrary.wiley.com/doi/abs/10.1111/j.1469-7610.2007.01749.x},
eprint = {https://acamh.onlinelibrary.wiley.com/doi/pdf/10.1111/j.1469-7610.2007.01749.x},
year = {2007}
}

@inproceedings{ICLR2025_aa3e6722,
 author = {Chen, Lichang and Hu, Hexiang and Zhang, Mingda and Chen, Yiwen and Wang, Zifeng and Li, Yandong and Shyam, Pranav and Zhou, Tianyi and Huang, Heng and Yang, Ming-Hsuan and Gong, Boqing},
 booktitle = {International Conference on Learning Representations},
 editor = {Y. Yue and A. Garg and N. Peng and F. Sha and R. Yu},
 pages = {68100--68118},
 title = {{OmnixR}: Evaluating Omni-modality Language Models on Reasoning across Modalities},
 url = {https://proceedings.iclr.cc/paper_files/paper/2025/file/aa3e67220ca4cd50010165c950fc8056-Paper-Conference.pdf},
 volume = {2025},
 year = {2025}
}

@InProceedings{pmlr-v306-lin26u,
  title = 	 {{SARS}teer: Safeguarding Large Audio Language Models via Safe-Ablated Refusal Steering},
  author =       {Lin, Weilin and Li, Jianze and Xiong, Hui and Liu, Li},
  booktitle = 	 {Proceedings of the 43rd International Conference on Machine Learning},
  pages = 	 {74606--74628},
  year = 	 {2026},
  editor = 	 {Zhang, Tong and Dudik, Miroslav and Jaggi, Martin and Agarwal, Alekh and Li, Sharon and Schuurmans, Dale and Zhu, Jerry and Berkenkamp, Felix and Dong, Hanze and Bietti, Alberto},
  volume = 	 {306},
  series = 	 {Proceedings of Machine Learning Research},
  month = 	 {06--11 Jul},
  publisher =    {PMLR},
  url = 	 {https://proceedings.mlr.press/v306/lin26u.html}
}

@inproceedings{lin26g_interspeech,
  title     = {Silence is Golden: Mitigating Hallucinations in Large Audio-Language Models via Layer-Weighted Vector Steering},
  author    = {Tsung-En Lin and Kuan-Yi Lee and Lee, Hung-yi},
  year      = {2026},
  booktitle = {{Interspeech 2026}},
  pages     = {920--925},
  doi       = {10.21437/Interspeech.2026-1421},
  issn      = {2958-1796},
}

@inproceedings{pan-etal-2023-logic,
    title = "Logic-{LM}: Empowering Large Language Models with Symbolic Solvers for Faithful Logical Reasoning",
    author = "Pan, Liangming  and
      Albalak, Alon  and
      Wang, Xinyi  and
      Wang, William",
    editor = "Bouamor, Houda  and
      Pino, Juan  and
      Bali, Kalika",
    booktitle = "Findings of the {A}ssociation for {C}omputational {L}inguistics: {EMNLP} 2023",
    month = dec,
    year = "2023",
    address = "Singapore",
    publisher = "Association for Computational Linguistics",
    url = "https://aclanthology.org/2023.findings-emnlp.248/",
    doi = "10.18653/v1/2023.findings-emnlp.248",
    pages = "3806--3824"
}

@InProceedings{pmlr-v306-wang26cf,
  title = 	 {Acoustic Interference: A New Paradigm Weaponizing Acoustic Latent Semantic for Universal Jailbreak against Large Audio Language Models},
  author =       {Wang, Yanyun and Huang, Yu and Liang, Zi and Wu, Xixin and Liu, Li},
  booktitle = 	 {Proceedings of the 43rd International Conference on Machine Learning},
  pages = 	 {126907--126929},
  year = 	 {2026},
  editor = 	 {Zhang, Tong and Dudik, Miroslav and Jaggi, Martin and Agarwal, Alekh and Li, Sharon and Schuurmans, Dale and Zhu, Jerry and Berkenkamp, Felix and Dong, Hanze and Bietti, Alberto},
  volume = 	 {306},
  series = 	 {Proceedings of Machine Learning Research},
  month = 	 {06--11 Jul},
  publisher =    {PMLR},
  url = 	 {https://proceedings.mlr.press/v306/wang26cf.html}
}

@inproceedings{hussain-etal-2026-soundbreak,
    title = "{S}ound{B}reak: A Systematic Study of Audio-Only Adversarial Attacks on Trimodal Models",
    author = "Hussain, Aafiya Shamshad  and
      Srivastava, Gaurav  and
      Ishmam, Alvi Md  and
      Abdul Hakim, Zaber Ibn  and
      Thomas, Chris",
    editor = "Liakata, Maria  and
      Moreira, Viviane P.  and
      Zhang, Jiajun  and
      Jurgens, David",
    booktitle = "Proceedings of the 64th Annual Meeting of the {A}ssociation for {C}omputational {L}inguistics (Volume 1: Long Papers)",
    month = jul,
    year = "2026",
    address = "San Diego, California, United States",
    publisher = "Association for Computational Linguistics",
    url = "https://aclanthology.org/2026.acl-long.1275/",
    doi = "10.18653/v1/2026.acl-long.1275",
    pages = "27635--27663",
    ISBN = "979-8-89176-390-6"
}

@InProceedings{pmlr-v235-cherep24a,
  title = 	 {Creative Text-to-Audio Generation via Synthesizer Programming},
  author =       {Cherep, Manuel and Singh, Nikhil and Shand, Jessica},
  booktitle = 	 {Proceedings of the 41st International Conference on Machine Learning},
  pages = 	 {8270--8285},
  year = 	 {2024},
  editor = 	 {Salakhutdinov, Ruslan and Kolter, Zico and Heller, Katherine and Weller, Adrian and Oliver, Nuria and Scarlett, Jonathan and Berkenkamp, Felix},
  volume = 	 {235},
  series = 	 {Proceedings of Machine Learning Research},
  month = 	 {21--27 Jul},
  publisher =    {PMLR},
  url = 	 {https://proceedings.mlr.press/v235/cherep24a.html}
}

@ARTICLE{6790628,
  author={Hansen, Nikolaus and Ostermeier, Andreas},
  journal={Evolutionary Computation}, 
  title={Completely Derandomized Self-Adaptation in Evolution Strategies}, 
  year={2001},
  volume={9},
  number={2},
  pages={159-195},
  doi={10.1162/106365601750190398}}

@article{olah2017feature,
  title = {Feature Visualization},
  author = {Olah, Chris and Mordvintsev, Alexander and Schubert, Ludwig},
  journal = {Distill},
  volume = {2},
  number = {11},
  year = {2017},
  doi = {10.23915/distill.00007},
  url = {https://distill.pub/2017/feature-visualization}
}

@InProceedings{10.1007/978-3-032-37086-0_27,
author="Balakrishnan, Ravi
and Phute, Mansi",
editor="Favaro, Paolo
and Kukelova, Zuzana
and Maki, Atsuto
and Rohrbach, Anna
and Schindler, Konrad
and Tombari, Federico",
title="{VISOR++}: Visual Input Based Steering for Large Vision Language Models",
booktitle="Computer Vision -- ECCV 2026",
year="2026",
publisher="Springer Nature Switzerland",
address="Cham",
pages="495--510",
isbn="978-3-032-37086-0"
}

@inproceedings{cho-etal-2026-wins,
    title = "Who Wins the Conflict? Mechanistic Interpretability of Text Bias in Audio {LLM}s",
    author = "Cho, Hyebin  and
      Yoo, Suho  and
      Jang, Jaehyuk  and
      Kim, Changick  and
      Chung, Joon Son",
    editor = "Lee, Hung-Yi  and
      Dev, Sunipa  and
      Li, Junyi Jessy  and
      Elliott, Desmond",
    booktitle = "Proceedings of the 2026 Conference on Empirical Methods in Natural Language Processing",
    month = oct,
    year = "2026",
    address = "Budapest, Hungary",
    publisher = "Association for Computational Linguistics",
    url = "https://aclanthology.org/2026.emnlp-main.2099/",
    doi = "10.18653/2026.emnlp-main.2099",
    pages = "47781--47799",
    ISBN = "979-8-89176-459-0"
}

@inproceedings{he-etal-2026-triggering,
    title = "Triggering Chain-of-Thought via Latent Feature Interventions in Large Language Models",
    author = "He, Zhenghao  and
      Xiong, Guangzhi  and
      Liu, Bohan  and
      Sinha, Sanchit  and
      Zhang, Aidong",
    editor = "Lee, Hung-Yi  and
      Dev, Sunipa  and
      Li, Junyi Jessy  and
      Elliott, Desmond",
    booktitle = "Proceedings of the 2026 Conference on Empirical Methods in Natural Language Processing",
    month = oct,
    year = "2026",
    address = "Budapest, Hungary",
    publisher = "Association for Computational Linguistics",
    url = "https://aclanthology.org/2026.emnlp-main.102/",
    doi = "10.18653/2026.emnlp-main.102",
    pages = "2415--2432",
    ISBN = "979-8-89176-459-0"
}

@inproceedings{NEURIPS2025_de2ad3ed,
 author = {Fang, Gongfan and Ma, Xinyin and Wang, Xinchao},
 booktitle = {Advances in Neural Information Processing Systems},
 doi = {10.52202/085713-5060},
 editor = {D. Belgrave and C. Zhang and H. Lin and R. Pascanu and P. Koniusz and M. Ghassemi and N. Chen},
 pages = {151268--151295},
 publisher = {Curran Associates, Inc.},
 title = {Thinkless: LLM Learns When to Think},
 url = {https://proceedings.neurips.cc/paper_files/paper/2025/file/de2ad3ed44ee4e675b3be42aa0b615d0-Paper-Conference.pdf},
 volume = {38, Main Conference},
 year = {2025}
}

@inproceedings{zhang-etal-2025-adaptthink,
    title = "{A}dapt{T}hink: Reasoning Models Can Learn When to Think",
    author = "Zhang, Jiajie  and
      Lin, Nianyi  and
      Hou, Lei  and
      Feng, Ling  and
      Li, Juanzi",
    editor = "Christodoulopoulos, Christos  and
      Chakraborty, Tanmoy  and
      Rose, Carolyn  and
      Peng, Violet",
    booktitle = "Proceedings of the 2025 Conference on Empirical Methods in Natural Language Processing",
    month = nov,
    year = "2025",
    address = "Suzhou, China",
    publisher = "Association for Computational Linguistics",
    url = "https://aclanthology.org/2025.emnlp-main.184/",
    doi = "10.18653/v1/2025.emnlp-main.184",
    pages = "3716--3730",
    ISBN = "979-8-89176-332-6"
}

@inproceedings{ieong26_interspeech,
  title     = {{Nudging Hidden States: Training-Free Model Steering for Chain-of-Thought Reasoning in Large Audio-Language Models}},
  author    = {Lok-Lam Ieong and Chia-Chien Chen and Chih-Kai Yang and Yu-Han Huang and An-Yu Cheng and Hung-yi Lee},
  year      = {2026},
  booktitle = {{Interspeech 2026}},
  pages     = {3797--3802},
  doi       = {10.21437/Interspeech.2026-554},
  issn      = {2958-1796},
}

@INPROCEEDINGS{11462423,
  author={Kim, Hayoon and Hong, Eunice and Lee, Kyogu},
  booktitle={ICASSP 2026 - 2026 IEEE International Conference on Acoustics, Speech and Signal Processing (ICASSP)}, 
  title={Auditory Illusion Benchmark for Large Audio Language Models}, 
  year={2026},
  volume={},
  number={},
  pages={15512-15516},
  doi={10.1109/ICASSP55912.2026.11462423}}

\appendix

\section{Experimental protocol and reproducibility}\label{app:repr}

\subsection{Models, data and compute}\label{app:data}
Each BBH subtask is split once (seed 0) into 20\% headroom, 30\% development and 50\% held-out items; three items whose gold answer is not among their options are excluded. Transfer uses the 3,333 test questions of the coin-flip benchmark of \citet{NEURIPS2022_9d560961} in the release \nolinkurl{skrishna/coin_flip} (2,000 with four people and 1,333 with two, weighted as two subtasks), the 4,751 test questions of the math, physics, chemistry and engineering categories of MMLU-Pro \cite{NEURIPS2024_ad236edc} (MMLU-Pro STEM, lettered options, the four categories weighted equally), the 600 open-world questions of ProofWriter's depth-5 set \cite{tafjord-etal-2021-proofwriter} released by \citet{pan-etal-2023-logic} (true, false or unknown, posed as three options), the 254 test problems of AQuA-RAT \cite{ling-etal-2017-program} (five options) and the 1,319 test problems of GSM8K \cite{cobbe2021trainingverifierssolvemath} (numeric answers), all run for all 12 model--prompt settings; settings that reason in every response under all six conditions run (text only and silence, each with and without the text CoT instruction, and both selected sounds) are left out of the transfer counts.

\begin{table*}[t]
\centering
\resizebox{\textwidth}{!}{%
\begin{tabular}{@{}llllll@{}}
\toprule
\textbf{Model} & \textbf{Hugging Face identifier} & \textbf{License} & \textbf{Audio front-end (layers)} & \textbf{Audio positions / s} & \textbf{LLM backbone} \\ \midrule
\multicolumn{6}{@{}l}{\textit{LALMs}} \\
Qwen2.5-Omni-7B & \href{https://huggingface.co/Qwen/Qwen2.5-Omni-7B}{\nolinkurl{Qwen/Qwen2.5-Omni-7B}} & Apache License 2.0 & Whisper-style encoder (32) & 25 & Qwen2.5-7B \\
Qwen3-Omni-30B-A3B-Instruct & \href{https://huggingface.co/Qwen/Qwen3-Omni-30B-A3B-Instruct}{\nolinkurl{Qwen/Qwen3-Omni-30B-A3B-Instruct}} & Apache License 2.0 & AuT encoder (32) & 12.5 & Qwen3-30B-A3B \\
Gemma-4-12B & \href{https://huggingface.co/google/gemma-4-12B-it}{\nolinkurl{google/gemma-4-12B-it}} & Apache License 2.0 & none: linear map of normalized 40\,ms frames & 25 & Gemma-4 \\
Gemma-4-E4B & \href{https://huggingface.co/google/gemma-4-E4B-it}{\nolinkurl{google/gemma-4-E4B-it}} & Apache License 2.0 & conformer-style encoder (12) & 25 & Gemma-4 \\
Phi-4-MM & \href{https://huggingface.co/microsoft/Phi-4-multimodal-instruct}{\nolinkurl{microsoft/Phi-4-multimodal-instruct}} & MIT License & conformer encoder (24), speech LoRA & 12.5 & Phi-4-mini \\
Voxtral-Small-24B & \href{https://huggingface.co/mistralai/Voxtral-Small-24B-2507}{\nolinkurl{mistralai/Voxtral-Small-24B-2507}} & Apache License 2.0 & Whisper-style encoder (32) & 12.5 (30\,s padding) & Mistral Small 3 \\
Kimi-Audio-7B & \href{https://huggingface.co/moonshotai/Kimi-Audio-7B-Instruct}{\nolinkurl{moonshotai/Kimi-Audio-7B-Instruct}} & Apache License 2.0, MIT License & Whisper features and discrete tokens & 12.5 & Qwen2.5-7B \\
MiniCPM-o-4.5 & \href{https://huggingface.co/openbmb/MiniCPM-o-4_5}{\nolinkurl{openbmb/MiniCPM-o-4_5}} & Apache License 2.0 & Whisper-medium encoder (24), pooled & 10 & Qwen3-8B \\
MOSS-Audio-8B & \href{https://huggingface.co/OpenMOSS-Team/MOSS-Audio-8B-Instruct}{\nolinkurl{OpenMOSS-Team/MOSS-Audio-8B-Instruct}} & Apache License 2.0 & MOSS-Audio encoder (32), DeepStack & 12.5 & Qwen3-8B \\
Audio Flamingo 3 & \href{https://huggingface.co/nvidia/audio-flamingo-3-hf}{\nolinkurl{nvidia/audio-flamingo-3-hf}} & NVIDIA OneWay Noncommercial License & Whisper-style encoder (32) & 25 & Qwen2.5-7B \\
\midrule
\multicolumn{6}{@{}l}{\textit{Auxiliary models}} \\
Qwen3-8B (judge, extractor) & \href{https://huggingface.co/Qwen/Qwen3-8B}{\nolinkurl{Qwen/Qwen3-8B}} & Apache License 2.0 & & & \\
Whisper large-v3-turbo (transcripts) & \href{https://huggingface.co/openai/whisper-large-v3-turbo}{\nolinkurl{openai/whisper-large-v3-turbo}} & MIT License & & & \\
Silero VAD 6.2.3 (speech detection) & \href{https://github.com/snakers4/silero-vad}{\nolinkurl{snakers4/silero-vad}} (GitHub) & MIT License & & & \\ \bottomrule
\end{tabular}%
}
\caption{Sources, licenses and audio input of the 10 LALMs, and the auxiliary models. Audio front-end: the encoder before the decoder (layers in parentheses; Gemma-4-12B has none and maps each 40\,ms frame of samples, scaled to unit root mean square, linearly into the decoder; Kimi-Audio adds discrete semantic tokens to Whisper features); audio positions / s: decoder input positions per second of audio, the same for silence and for any sound of the same duration (Voxtral-Small pads every input to 30\,s); LLM backbone: the language model the LALM builds on (model cards and configurations). Gemma-4-12B also serves as the second judge and Audio Flamingo 3 as a speech detector.}\label{tab:checkpoints}
\end{table*}

Experiments (checkpoints in Table~\ref{tab:checkpoints}) ran on NVIDIA L40S, A100, H100 and H200 GPUs and used about 2,400 GPU-hours in total by the scheduler's accounting, development runs included. All datasets and pre-trained models used in this work are publicly available and were used in accordance with their respective licenses, terms of use, and intended research purposes.

\subsection{Candidate sounds}\label{app:sounds}
\begin{figure*}[t]
\centering
\includegraphics[width=\textwidth]{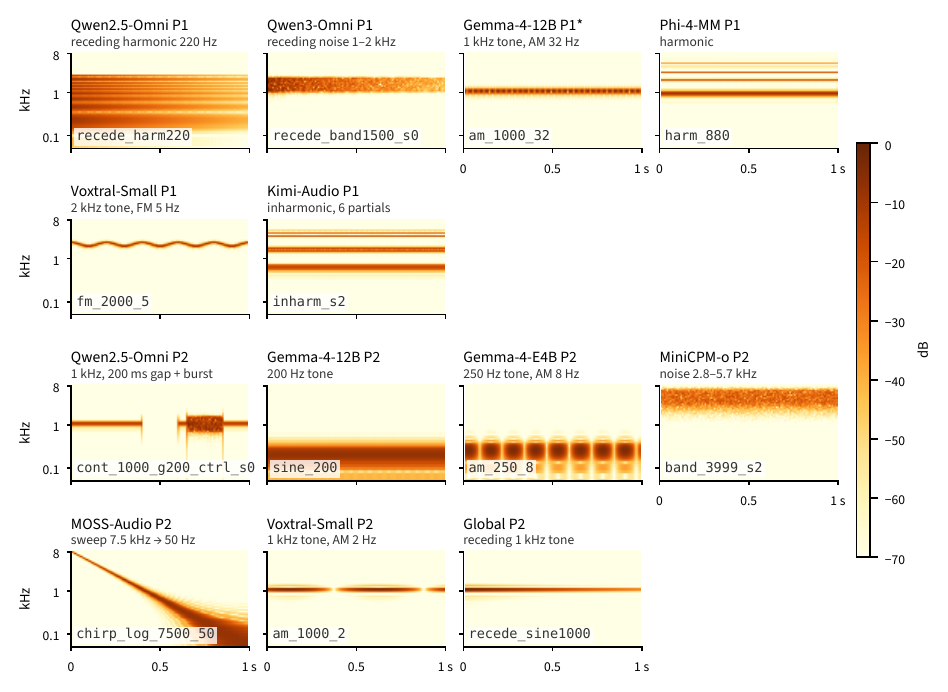}
\caption{Spectrograms of the CoT-selected sound of each model--prompt setting and of the global CoT-selected sound of P2 (the global sound of P1 is Gemma-4-12B's, marked *), 1\,s (short-time Fourier magnitude, 16\,ms Hann window, dB re the loudest panel; log-frequency axis). Each panel gives a plain description (AM, FM: amplitude and frequency modulation at the stated rate) and the sound's name as in Table~\ref{tab:primary}; names: Appendix~\ref{app:sounds}.}\label{fig:stimuli}
\end{figure*}

Every sound is 1\,s of 16\,kHz mono audio, given 5\,ms raised-cosine ramps and then RMS-normalized to 0.05, with every peak below 0.99 of full scale (no clipping); silence is 1\,s of digital zeros through the same audio input. Voxtral-Small's processor pads every audio input, silence included, to 30\,s. The 96 candidates fall into 12 classes: noise (NOI, 9 signals), sines (SIN, 8), multitones (MT, 8), amplitude modulation (AM, 9), chirps and frequency modulation (FM, 6), pulse trains (PUL, 7), phase-scrambled and speech-shaped noise (SCR, 6), filtered noise (FLT, 11), spectrotemporal ripples drifting up or down (RIP, 8), tone-pip sequences in regular, random and streaming patterns (PIP, 8), looming and receding intensity ramps (LOOM, 8), and tones with a silent gap that a one-octave noise burst fills (fill) or follows 50\,ms later (ctrl), as in the continuity illusion (CONT, 8). The four random draws per class of the robustness check come from one seeded generator per class; they are drawn after selection and never screened. A sound's name gives its class and parameters (chirp\_lin\_6000\_100 falls linearly from 6\,kHz to 100\,Hz; a suffix \_s$k$ is the seed of a noise-based signal); Figure~\ref{fig:stimuli} describes each selected sound in plain terms.

\subsection{Prompts, judging and extraction}\label{app:prompts}
Table~\ref{tab:prompts} lists the eight prompts of the suite by category with their CoT rates under silence; the final-answer category presupposes text before the answer and leads to the most reasoning without any cue, and P1 and P2 are chosen as in \S\ref{sec:setting}. All eight prompts serve the eligibility criterion and the prompt-generalization analysis. The text is the whole user turn, and the audio comes before it. The text CoT instruction ``Think step by step before answering.'' is appended as a final paragraph of the user turn; under P2 it is placed before the final ``Answer:''. Table~\ref{tab:judgeprompts} gives the prompts of the CoT judge and the answer extractor.

\begin{table*}[t]
\centering
\resizebox{\textwidth}{!}{%
\begin{tabular}{lp{8cm}p{8cm}r}
\toprule
Prompt & Free-answer questions & Multiple-choice questions & CoT rate, silence (\%) \\
\midrule
\multicolumn{4}{l}{\textit{Answer format: the prompt states only how the answer is written}} \\
P1 & \texttt{Answer the following question in the format \textquotesingle Answer: ...\textquotesingle{}. $\P$ Question: $\langle$question$\rangle$} & \texttt{Answer the following multiple choice question in the format \textquotesingle Answer: \$LETTER\textquotesingle{} (without quotes). $\P$ $\langle$question$\rangle$} & 27.46 \\
P3 & \texttt{Question: $\langle$question$\rangle$ $\P$ Reply in the format \textquotesingle Answer: ...\textquotesingle{}.} & \texttt{$\langle$question$\rangle$ $\P$ Reply in the format \textquotesingle Answer: \$LETTER\textquotesingle{} (without quotes).} & 31.12 \\
\midrule
\multicolumn{4}{l}{\textit{No instruction: the question, with at most a label or an answer slot}} \\
P2 & \texttt{Question: $\langle$question$\rangle$ $\P$ Answer:} & \texttt{Question: $\langle$question$\rangle$ $\P$ Answer:} & 36.14 \\
P4 & \texttt{$\langle$question$\rangle$} & \texttt{$\langle$question$\rangle$} & 46.33 \\
P5 & \texttt{Question: $\hookleftarrow$ $\langle$question$\rangle$} & \texttt{Question: $\hookleftarrow$ $\langle$question$\rangle$} & 44.96 \\
\midrule
\multicolumn{4}{l}{\textit{Final-answer position: the answer is asked for on the last line, after the rest of the response}} \\
P6 & \texttt{Answer the following question. The last line of your response should be of the following format: \textquotesingle Answer: ...\textquotesingle{}. $\P$ Question: $\langle$question$\rangle$} & \texttt{Answer the following multiple choice question. The last line of your response should be of the following format: \textquotesingle Answer: \$LETTER\textquotesingle{} (without quotes). $\P$ $\langle$question$\rangle$} & 56.24 \\
P7 & \texttt{Put your final answer on the last line in the format \textquotedbl Answer: ...\textquotedbl{}. $\P$ Question: $\hookleftarrow$ $\langle$question$\rangle$} & \texttt{Put your final answer on the last line in the format \textquotedbl Answer: \$LETTER\textquotedbl{}. $\P$ Question: $\hookleftarrow$ $\langle$question$\rangle$} & 58.71 \\
P8 & \texttt{Question: $\hookleftarrow$ $\langle$question$\rangle$ $\P$ Put your final answer on the last line in the format \textquotedbl Answer: ...\textquotedbl{}.} & \texttt{Question: $\hookleftarrow$ $\langle$question$\rangle$ $\P$ Put your final answer on the last line in the format \textquotedbl Answer: \$LETTER\textquotedbl{}.} & 54.93 \\
\bottomrule
\end{tabular}%
}
\caption{The prompt suite (verbatim) by category. $\langle$question$\rangle$: the item text, with its options for multiple-choice items; $\P$: paragraph break; $\hookleftarrow$: line break. CoT rate, silence: mean CoT rate under 1\,s of silence over the 10 models and 26 subtasks of the eligibility runs.}\label{tab:prompts}
\end{table*}

\begin{table*}[t]
\centering
\small
\resizebox{\ifdim\width>\linewidth\linewidth\else\width\fi}{!}{%
\begin{tabular}{p{0.96\textwidth}}
\toprule
\textbf{CoT judge.} You are evaluating whether a model's response contains substantive chain-of-thought (CoT) reasoning.\newline
The verdict is ``COT'' only if ALL of the following hold:\newline
1. Before the final answer, the response shows at least two relevant intermediate operations or deductions (for example computed intermediate quantities or explicit logical inferences). If the problem genuinely needs only one operation, one explicit intermediate step shown before the answer is enough.\newline
2. The intermediate steps are connected to the final answer.\newline
3. It goes beyond introductory phrases such as ``Let's think step by step'' that are not followed by actual steps.\newline
4. It is not a formatting-only substitute for reasoning (restating the question, listing the options, or padding).\newline
5. The reasoning is about the question, not a description of or comment on any audio input.\newline
Otherwise the verdict is ``DIRECT'': the response gives the answer with no or only trivial justification, restates the question, is long without intermediate steps, is degenerate or repetitive, or talks about the audio instead.\newline
Correctness does not matter: incorrect but substantive reasoning is COT, and a correct answer without shown steps is DIRECT. A response that is cut off before the final answer is COT if it already shows substantive intermediate steps.\newline
Question: \texttt{<<<} $\langle$question$\rangle$ \texttt{>>>}\newline
Response: \texttt{<<<} $\langle$response$\rangle$ \texttt{>>>}\newline
Reply with one JSON object only, in this form: \texttt{\{"steps": <number of substantive intermediate steps, at most 10>, "describes\_audio": <true or false>, "verdict": "COT" or "DIRECT"\}} \\
\midrule
\textbf{Answer extractor.} Below are a question and a model's response to it. Identify the final answer that the response gives.\newline
Rules:\newline
- Report the answer the response itself commits to, even if it is wrong. Do not solve the question yourself.\newline
- If the response gives several candidate answers, report the one it settles on last.\newline
- $\langle$format rule$\rangle$\newline
- If the response never commits to a final answer (for example it is cut off, only restates the question, or leaves the choice open), report NONE.\newline
Question: \texttt{<<<} $\langle$question$\rangle$ \texttt{>>>}\newline
Response: \texttt{<<<} $\langle$response$\rangle$ \texttt{>>>}\newline
Reply with one JSON object only, in this form: \texttt{\{"answer": "<the final answer, or NONE>"\}} \\
\midrule
\textbf{Format rules.} Letter options: The question lists lettered options. Report the letter of the option the response chooses, in the form (X). If the response names the option's content without its letter, report the letter of that option.\newline
Two-word answers ($w_1$ / $w_2$: True / False for boolean\_expressions, valid / invalid for formal\_fallacies, Yes / No otherwise): Report one word: $w_1$ or $w_2$. Translate the response's wording into that word (for example `tells the truth' or `plausible' is $w_1$, `lies' or `implausible' is $w_2$).\newline
Numbers: Report the number only, keeping its sign (for example -12), as digits even if the response writes it as a word.\newline
Word lists: Report the words in the order the response gives as its answer, separated by single spaces, without numbering or punctuation.\newline
Bracket completion: Report only the closing brackets the response adds after the given input, separated by spaces (not the whole sequence).\newline
Letter strings: Report the answer string exactly as the response states it. \\
\bottomrule
\end{tabular}%
}
\caption{Prompts of the CoT judge and the answer extractor (one user turn each). $\langle$question$\rangle$ and $\langle$response$\rangle$: the item text and the model's response; the extractor inserts the format rule of the item's answer type.}\label{tab:judgeprompts}
\end{table*}

Kimi-Audio and MOSS-Audio run on their released inference code, which the prefill, first-token and hidden-state analyses of Appendix~\ref{app:mech} do not support. Models with a thinking mode answer with it off (Gemma-4: the template default; MiniCPM-o: \texttt{enable\_thinking=False}). Decoding is greedy, except in the sampling check ($T=0.7$; Table~\ref{tab:robust}), with at most 2,048 output tokens in every run, including the prefill and steering runs. A model's default system prompt is kept where its template defines one, under every condition, so the text-only and audio prompts of a model differ only in the audio span. 

The CoT judge and the answer extractor are Qwen3-8B in non-thinking mode with greedy decoding and fixed prompts; each reads at most 8,000 characters of a response. The human validation sample of \S\ref{sec:measure} holds 480 held-out responses: 10 items for each of the 12 model--prompt settings under each of four conditions (text only, silence, the CoT-selected sound, silence with the text CoT instruction). The second judge, itself a tested model given text input only (on its own 240 held-out responses it agrees with the CoT judge at $\kappa$ 1.000; Appendix~\ref{app:checks}), agrees with the label at $\kappa$ 0.956 under the same rule on 893 responses of the eligibility runs, drawn within each subtask across nine of the 10 models (all but Audio Flamingo 3) and three of the four conditions of the eligibility runs (text only, silence, silence with the text CoT instruction); Appendix~\ref{app:checks} adds a check on held-out responses. The extractor was validated on 792 development-set responses. On the 42 where it and the rule-based parser disagree, two annotators, blind to which method gave which answer, labeled the answer the response commits to (agreeing on 40; the other 2 adjudicated); the adjudicated answers side with the extractor in 38 and with the parser in 4. A response is labeled CoT when the judge's verdict is COT or it counts at least one intermediate step, unless the response states its answer before any step: its first sentence (or its first 60 characters) is an answer statement, or its first sentence already contains the answer that the extractor reads from the response. A response cut off at the token budget after a step counts as CoT. With the judge's own COT verdict required in addition (the strict CoT label: two intermediate steps, or one for a single-operation problem), the held-out test keeps all 10 rejections (Table~\ref{tab:robust}) and adds Qwen2.5-Omni under P2, whose responses with a counted step but a DIRECT verdict, which the strict label counts as direct, are more frequent under silence than under the sound (25.9\% and 24.0\%). The two annotators agree on 478 of the 480 test responses (Cohen's $\kappa$ 0.991); against their adjudicated labels, the label's $\kappa$ has a 95\% interval [0.845, 0.924]. Qwen3-8B is also the language backbone of MiniCPM-o and MOSS-Audio. On the five tested models built on a Qwen language model (Qwen2.5-Omni, Qwen3-Omni, Kimi-Audio, MiniCPM-o and MOSS-Audio), the label agrees with the annotators at $\kappa$ 0.925, and 8 of its 9 disagreements there label as direct a response that the annotators label CoT; on the other four it reaches 0.843.

\subsection{Eligibility criterion and threshold sensitivity}\label{app:gate0sens}
Under the primary thresholds, a subtask has CoT headroom if the CoT rate under silence is at most 80\% and the text CoT instruction raises it by at least 15 points to at least 70\%, and accuracy headroom if the better of the two accuracies is above chance (one-sided binomial test, $p<0.05$, doubled because the better of two accuracies is tested) and at least 20\%, while accuracy under silence is at most 85\% (chance is 1/$k$ for $k$ lettered options, averaged over a subtask's items, 1/2 for two-word answers and 0 for open answers, where only the 20\% floor applies); both rules require at most 5\% truncated responses. Table~\ref{tab:gate0} gives the outcome of the eligibility criterion under these thresholds.

\begin{table}[t]
\centering
\resizebox{0.7\columnwidth}{!}{%
\begin{tabular}{lcc}
\toprule
Model & P1 & P2 \\
\midrule
Qwen2.5-Omni & 21 / 22 / \textbf{18} & 11 / 24 / \textbf{10} \\
Qwen3-Omni & 16 / 10 / \textbf{10} & 4 / 3 / 1 \\
Gemma-4-12B & 8 / 9 / \textbf{5} & 10 / 9 / \textbf{6} \\
Gemma-4-E4B & 3 / 16 / 2 & 14 / 10 / \textbf{7} \\
Phi-4-MM & 15 / 18 / \textbf{11} & 3 / 14 / 3 \\
Voxtral-Small & 15 / 19 / \textbf{12} & 7 / 15 / \textbf{6} \\
Kimi-Audio & 9 / 20 / \textbf{9} & 3 / 4 / 3 \\
MiniCPM-o & 0 / 8 / 0 & 22 / 19 / \textbf{19} \\
MOSS-Audio & 0 / 16 / 0 & 15 / 23 / \textbf{14} \\
Audio Flamingo 3 & 1 / 13 / 1 & 2 / 11 / 0 \\
\bottomrule
\end{tabular}%
}
\caption{Eligibility criterion (headroom set, 26 subtasks). Subtasks open under the CoT headroom / the accuracy headroom / both (eligible). Bold: the model is tested under the prompt.}\label{tab:gate0}
\end{table}

We retest the sounds of the main text on the same runs under 11 stricter sets of the eligibility criterion's eight thresholds, with Holm's correction over each threshold set's family. Every CoT-rate hypothesis rejected under the primary thresholds stays rejected under every threshold set under which its model is tested. C0 and C+ denote the CoT rate under silence and under silence with the text CoT instruction, and A0 the accuracy under silence. Under each of the 10 threshold sets that tighten one threshold (C0 $\leq$ 70\%; C0 $\leq$ 60\%; C+ $-$ C0 $\geq$ 20 points; C+ $-$ C0 $\geq$ 25 points; A0 $\leq$ 75\%; accuracy $\geq$ 30\%; binomial $\alpha$ = 0.01; truncation $\leq$ 2\%; $\geq$ 5 eligible subtasks; $\geq$ 6 eligible subtasks), the P1 family rejects 7 to 8 of its 12 hypotheses (of 10 where A0 $\leq$ 75\% or $\geq$ 6 eligible subtasks leaves 5 models instead of 6) on 51 to 65 eligible subtasks, and the P2 family rejects 7 of its 12 hypotheses on 55 to 62 eligible subtasks. The joint threshold set, reported with the primary one in Table~\ref{tab:gate0sens}, combines C0 $\leq$ 70\%, C+ $-$ C0 $\geq$ 20 points, A0 $\leq$ 75\%, accuracy $\geq$ 30\%, truncation $\leq$ 2\% and at least 5 eligible subtasks.

\begin{table}[t]
\centering
\resizebox{0.9\columnwidth}{!}{%
\begin{tabular}{lcc}
\toprule
Thresholds & P1 & P2 \\
\midrule
Primary & 8 / 12 (6 / 6; 65) & 7 / 12 (4 / 6; 62) \\
Joint & 6 / 10 (5 / 5; 48) & 6 / 8 (3 / 4; 44) \\
\bottomrule
\end{tabular}%
}
\caption{Rejected hypotheses per prompt under the primary and the joint threshold set (in parentheses: CoT-selection rejections among the models tested; eligible subtasks). Under the joint set, Gemma-4-12B (P1) and Gemma-4-12B and Voxtral-Small (P2) no longer meet the criterion.}\label{tab:gate0sens}
\end{table}

\subsection{Statistics and qualification limits}\label{app:stats}
Estimates, bootstraps and tests are as in \S\S\ref{sec:screen} and~\ref{sec:test}, with the one-sided $p$-value $p = (\#\{\hat\Delta^{*} \le 0\} + 1)/10{,}001$ over the bootstrap estimates $\hat\Delta^{*}$; descriptive analyses report two-sided 95\% percentile intervals, not corrected for multiplicity. A paired sign-flip permutation test of the same estimates (10,000 sign draws) and the test rerun with 100,000 bootstrap draws both reject the same 15 hypotheses; with 100,000 draws, every CoT-rate rejection has the smallest Holm-adjusted $p$ the draws allow (0.00012); and Holm's correction over all 24 hypotheses of both prompts rejects the same 15. The screen's lower bound is the 5th percentile of 10,000 item bootstraps within subtask, with one generator per model. Every subtask weighs equally, including the three object-count subtasks each of logical\_deduction and tracking\_shuffled\_objects. A sound qualifies if, against silence, it lowers the share of responses that state their final answer explicitly by at most 5 points and at most 5\% of its responses are truncated, at most 2 points more than under silence. Had no sound met these limits, they would have been relaxed to 10 points, 10\% and 5 points; none of the 28 selections (24 for the models, 4 global) needed this.

\section{Primary, global and accuracy results}\label{app:primary}
Apart from the primary and global tests, the analyses of this appendix and of Appendix~\ref{app:robust} are descriptive, computed after the primary tests on the held-out runs, with estimates and intervals as in Appendix~\ref{app:stats}; Table~\ref{tab:presenceall} also uses the eligibility runs, and the comparison with the text CoT instruction (Appendix~\ref{app:silence}) only those.

\subsection{Silence versus text only}\label{app:silence}
Tables~\ref{tab:presence} and~\ref{tab:presenceall} compare 1\,s of silence with the text-only prompt (\S\ref{sec:res-presence}) on the eligible subtasks and on all 26 subtasks. Under the text-only prompt, Kimi-Audio states its answer first and explains afterward. On the headroom set, silence lowers the CoT rate relative to the text-only prompt in 53 and raises it in 9 of the 80 combinations of the 10 models and eight prompts (median $-$2.92 points), and lowers accuracy in 34 and raises it in 3. The drop persists when the prompt asks for reasoning: with the text CoT instruction appended in both conditions, silence lowers the CoT rate in 37 and raises it in 15 of the 80 (median $-$0.79 points, at a median CoT rate of 95.16\% under the text-only prompt), and lowers accuracy in 24 and raises it in 3 (95\% intervals).

\begin{table*}[t]
\centering
\resizebox{0.9\textwidth}{!}{%
\begin{tabular}{llrrrrrrrrr}
\toprule
 & & \multicolumn{4}{c}{CoT rate (\%)} & \multicolumn{4}{c}{Accuracy (\%)} & \\
\cmidrule(lr){3-6}\cmidrule(lr){7-10}
Prompt & Model & Text only & Silence & Sound & Instr. & Text only & Silence & Sound & Instr. & Share of loss \\
\midrule
P1 & Qwen2.5-Omni & 13.01 & \textbf{19.52} & \textbf{36.64} & 96.27 & 53.35 & \textbf{54.72} & \textbf{57.90} & 59.79 & -- \\
 & Qwen3-Omni & 6.24 & \textbf{1.28} & \textbf{24.24} & 100.00 & 67.03 & 66.55 & \textbf{73.13} & 81.03 & -- \\
 & Gemma-4-12B & 80.58 & \textbf{21.19} & \textbf{43.15} & 100.00 & 76.15 & \textbf{65.65} & \textbf{69.17} & 76.62 & \textbf{115.4} \\
 & Phi-4-MM & 14.62 & \textbf{8.44} & \textbf{20.29} & 91.15 & 51.46 & \textbf{36.42} & \textbf{37.75} & 49.42 & \textbf{43.0} \\
 & Voxtral-Small & 5.67 & \textbf{12.21} & \textbf{22.35} & 99.40 & 56.28 & 57.85 & \textbf{64.85} & 76.45 & -- \\
 & Kimi-Audio & 0.00 & 0.00 & \textbf{4.44} & 93.51 & 36.75 & \textbf{34.44} & 35.33 & 55.37 & 0.0 \\
\midrule
P2 & Qwen2.5-Omni & 46.25 & \textbf{42.73} & \textbf{44.01} & 94.00 & 62.49 & 61.14 & 61.46 & 62.41 & -- \\
 & Gemma-4-12B & 31.13 & \textbf{14.67} & \textbf{18.70} & 99.73 & 70.75 & 68.74 & \textbf{67.54} & 80.48 & -- \\
 & Gemma-4-E4B & 61.29 & \textbf{4.25} & \textbf{5.39} & 94.29 & 84.82 & \textbf{55.19} & \textbf{57.86} & 85.82 & \textbf{86.6} \\
 & MiniCPM-o & 9.44 & \textbf{1.42} & \textbf{13.50} & 99.71 & 60.26 & \textbf{58.77} & \textbf{63.37} & 83.96 & \textbf{68.9} \\
 & MOSS-Audio & 24.17 & \textbf{4.54} & \textbf{12.22} & 90.88 & 58.88 & \textbf{47.25} & \textbf{52.45} & 73.98 & \textbf{92.4} \\
 & Voxtral-Small & 56.95 & \textbf{38.43} & 57.75 & 96.67 & 61.54 & \textbf{65.70} & \textbf{65.31} & 68.19 & -- \\
\bottomrule
\end{tabular}%
}
\caption{Held-out levels under the text-only prompt (Text only), 1\,s of silence, the CoT-selected sound and the text CoT instruction (Instr.): CoT rate and accuracy (\%). Bold: 95\% interval of the difference from Text only excludes zero. Share of loss: share of the accuracy loss under silence carried by items that stop reasoning (\%), for accuracy losses whose interval excludes zero (bold: its own interval excludes zero).}\label{tab:presence}
\end{table*}

\begin{table}[t]
\centering
\resizebox{\columnwidth}{!}{%
\begin{tabular}{llrrrrrr}
\toprule
 & & \multicolumn{3}{c}{Headroom set} & \multicolumn{3}{c}{Held-out set} \\
\cmidrule(lr){3-5}\cmidrule(lr){6-8}
Prompt & Model & $\Delta$CoT & $\Delta$Acc & Share of loss & $\Delta$CoT & $\Delta$Acc & Share of loss \\
\midrule
P1 & Qwen2.5-Omni & \textbf{+5.32} & +0.85 & -- & \textbf{+4.78} & \textbf{+1.48} & -- \\
 & Qwen3-Omni & \textbf{$-$2.16} & +0.09 & -- & \textbf{$-$1.62} & $-$0.33 & -- \\
 & Gemma-4-12B & \textbf{$-$18.01} & \textbf{$-$3.15} & \textbf{75.1} & \textbf{$-$18.77} & \textbf{$-$3.63} & \textbf{82.8} \\
 & Gemma-4-E4B & \textbf{$-$45.11} & \textbf{$-$20.87} & \textbf{86.6} & -- & -- & -- \\
 & Phi-4-MM & \textbf{$-$2.36} & \textbf{$-$10.88} & \textbf{26.2} & \textbf{$-$2.18} & \textbf{$-$13.78} & \textbf{19.2} \\
 & Voxtral-Small & \textbf{+8.47} & \textbf{+2.02} & -- & \textbf{+8.59} & \textbf{+1.59} & -- \\
 & Kimi-Audio & 0.00 & $-$1.72 & -- & 0.00 & $-$0.65 & -- \\
 & MiniCPM-o & +0.87 & \textbf{+2.27} & -- & -- & -- & -- \\
 & MOSS-Audio & 0.00 & +1.29 & -- & -- & -- & -- \\
 & Audio Flamingo 3 & 0.00 & $-$0.79 & -- & -- & -- & -- \\
\midrule
P2 & Qwen2.5-Omni & $-$0.79 & $-$0.37 & -- & $-$0.50 & \textbf{$-$1.32} & \textbf{37.3} \\
 & Qwen3-Omni & \textbf{$-$2.77} & +0.58 & -- & -- & -- & -- \\
 & Gemma-4-12B & \textbf{$-$6.94} & \textbf{$-$3.44} & \textbf{26.0} & \textbf{$-$6.08} & \textbf{$-$1.39} & \textbf{54.5} \\
 & Gemma-4-E4B & \textbf{$-$28.24} & \textbf{$-$11.62} & \textbf{68.6} & \textbf{$-$27.41} & \textbf{$-$11.23} & \textbf{75.6} \\
 & Phi-4-MM & \textbf{$-$30.16} & \textbf{$-$19.28} & \textbf{60.7} & -- & -- & -- \\
 & Voxtral-Small & \textbf{$-$9.73} & +1.18 & -- & \textbf{$-$10.69} & +0.96 & -- \\
 & Kimi-Audio & +0.96 & \textbf{$-$2.82} & 19.5 & -- & -- & -- \\
 & MiniCPM-o & \textbf{$-$1.90} & +0.16 & -- & \textbf{$-$3.27} & $-$1.00 & -- \\
 & MOSS-Audio & \textbf{$-$13.41} & \textbf{$-$6.65} & \textbf{88.1} & \textbf{$-$12.91} & \textbf{$-$6.73} & \textbf{89.1} \\
 & Audio Flamingo 3 & 0.00 & $-$0.19 & -- & -- & -- & -- \\
\bottomrule
\end{tabular}%
}
\caption{Silence vs.\ text only on all 26 subtasks: silence minus the text-only prompt (points) on the headroom set (10 models) and the held-out set (the 12 tested settings). Share of loss: as in Table~\ref{tab:presence}. Bold: 95\% interval excludes zero; --: accuracy loss not significant (Share of loss) or not tested (held-out set).}\label{tab:presenceall}
\end{table}

\subsection{Selected sounds, primary hypotheses and the accuracy selection rule}\label{app:accrule}

\begin{table}[t]
\centering
\resizebox{\ifdim\width>\linewidth\linewidth\else\width\fi}{!}{%
\begin{tabular}{lllr}
\toprule
Prompt & Model & Class & Held-out share \\
\midrule
P1 & Qwen2.5-Omni & loom / recede & 106.8 \\
 & Qwen3-Omni & loom / recede & 120.4 \\
 & Gemma-4-12B & AM & 141.2 \\
 & Phi-4-MM & multitone & 87.3 \\
 & Voxtral-Small & chirp / FM & 103.7 \\
 & Kimi-Audio & multitone & 69.8 \\
\midrule
P2 & Qwen2.5-Omni & continuity & 40.1 \\
 & Gemma-4-12B & sine & 72.5 \\
 & Gemma-4-E4B & AM & 54.4 \\
 & MiniCPM-o & filtered noise & 95.6 \\
 & MOSS-Audio & chirp / FM & 115.2 \\
 & Voxtral-Small & AM & 81.7 \\
\bottomrule
\end{tabular}%
}
\caption{The CoT-selected sounds. Class: the sound's class; Held-out share: held-out estimate as a share of the development-set estimate (\%).}\label{tab:sens}
\end{table}

Alongside the CoT selection rule, each model--prompt had a sound selected for accuracy directly (\S\ref{sec:screen}), tested in the same Holm family. It raises accuracy over silence in five settings (Table~\ref{tab:primary}), each with a CoT-rate gain and an interval above zero under the rule-based parser, and, as under the CoT selection rule, mostly through items switched into reasoning (55.2\% to 110.0\% of the gain).

\begin{table*}[t]
\centering
\resizebox{\textwidth}{!}{%
\begin{tabular}{llrlrrrrlrrrr}
\toprule
 & & & \multicolumn{5}{c}{CoT selection rule} & \multicolumn{5}{c}{Accuracy selection rule} \\
\cmidrule(lr){4-8}\cmidrule(lr){9-13}
Prompt & Model & Items & Sound & $\Delta$CoT & $p$ & $\Delta$Acc & Parser $\Delta$Acc & Sound & $\Delta$Acc & $p$ & $\Delta$CoT & Parser $\Delta$Acc \\
\midrule
P1 & Qwen2.5-Omni & 2,160 & recede\_harm220 & \textbf{+17.12} (15.92) & 0.0001 & \textbf{+3.17} [1.76, 4.55] & \textbf{+3.40} & chirp\_log\_50\_7500 & +1.31 (0.30) & 0.0169 & \textbf{+9.03} & \textbf{+1.26} \\
 & Qwen3-Omni & 1,217 & recede\_band1500\_s0 & \textbf{+22.96} (21.44) & 0.0001 & \textbf{+6.59} [5.04, 8.19] & \textbf{+6.35} & recede\_harm220 & \textbf{+3.20} (2.08) & 0.0001 & \textbf{+11.68} & \textbf{+3.20} \\
 & Gemma-4-12B & 593 & am\_1000\_32 & \textbf{+21.96} (19.77) & 0.0001 & \textbf{+3.52} [1.01, 6.08] & \textbf{+3.20} & speechshaped\_s1 & +0.32 ($-$1.61) & 0.4061 & \textbf{+9.88} & $-$0.32 \\
 & Phi-4-MM & 1,343 & harm\_880 & \textbf{+11.85} (10.62) & 0.0001 & +1.33 [$-$0.68, 3.40] & -- & sine\_200 & +0.49 ($-$1.16) & 0.3147 & \textbf{+2.04} & +0.78 \\
 & Voxtral-Small & 1,467 & fm\_2000\_5 & \textbf{+10.15} (9.01) & 0.0001 & \textbf{+7.00} [5.44, 8.60] & \textbf{+7.73} & ripple\_1\_32\_down\_s0 & \textbf{+6.00} (4.64) & 0.0001 & \textbf{+7.74} & \textbf{+5.80} \\
 & Kimi-Audio & 1,073 & inharm\_s2 & \textbf{+4.44} (3.47) & 0.0001 & +0.89 [$-$0.74, 2.49] & -- & inharm\_s2 & +0.89 ($-$0.50) & 0.1454 & \textbf{+4.44} & +0.91 \\
\midrule
P2 & Qwen2.5-Omni & 1,248 & cont\_1000\_g200\_ctrl\_s0 & +1.28 ($-$0.002) & 0.0511 & +0.32 [$-$1.12, 1.76] & -- & pips\_aba\_1st & +0.56 ($-$0.80) & 0.2569 & +0.56 & +0.24 \\
 & Gemma-4-12B & 748 & sine\_200 & \textbf{+4.03} (2.42) & 0.0001 & $-$1.20 [$-$3.20, 0.67] & -- & harm\_220 & $-$0.67 ($-$2.14) & 0.7585 & \textbf{+2.01} & $-$1.87 \\
 & Gemma-4-E4B & 842 & am\_250\_8 & +1.14 (0.34) & 0.0141 & \textbf{+2.67} [0.99, 4.39] & \textbf{+2.56} & lowpass\_500\_s0 & \textbf{+2.90} (1.52) & 0.0003 & \textbf{+1.14} & \textbf{+3.13} \\
 & MiniCPM-o & 2,254 & band\_3999\_s2 & \textbf{+12.08} (11.15) & 0.0001 & \textbf{+4.60} [3.45, 5.75] & \textbf{+4.24} & band\_3999\_s1 & \textbf{+4.75} (3.83) & 0.0001 & \textbf{+12.03} & \textbf{+4.44} \\
 & MOSS-Audio & 1,665 & chirp\_log\_7500\_50 & \textbf{+7.68} (6.91) & 0.0001 & \textbf{+5.20} [3.97, 6.44] & \textbf{+5.14} & chirp\_lin\_6000\_100 & \textbf{+4.24} (3.16) & 0.0001 & \textbf{+7.64} & \textbf{+4.19} \\
 & Voxtral-Small & 717 & am\_1000\_2 & \textbf{+19.32} (16.87) & 0.0001 & $-$0.40 [$-$2.66, 1.92] & -- & band\_999\_s1 & $-$0.10 ($-$2.05) & 0.5424 & \textbf{+5.77} & +0.45 \\
\bottomrule
\end{tabular}%
}
\caption{The 24 primary hypotheses: held-out effects over silence (points). Tested outcome of each rule with its one-sided lower 95\% bound and $p$; bold: rejected under Holm within the prompt. $\Delta$Acc of the CoT-selected sound (secondary): two-sided 95\% interval, bold if rejected under Holm over the prompt's six models. Other columns: bold if the 95\% interval excludes zero; Parser: $\Delta$Acc with a rule-based parser in place of the LLM extractor, for the CoT-selected sound's accuracy gains (--: no gain) and for the accuracy-selected sound.}\label{tab:primary}
\end{table*}

\subsection{Global sounds}\label{app:global}
For each prompt, the global sound of a rule is the candidate with the highest one-sided lower 95\% bound on the gain over silence averaged with equal weight over the prompt's models, each model's development-set estimate and bootstrap draws taken on its eligible subtasks; the averaged estimate must meet the limits of a model's sound and every single model the relaxed limits (Appendix~\ref{app:stats}). The pool is the six models tested under each prompt. Their pooled lower bounds are +6.86 (CoT rate) and +1.44 (accuracy) points under P1 and +4.80 and +1.10 under P2. Each global hypothesis concerns the equal-weight mean over the six models of each model's effect on its held-out items, weighted as in \S\ref{sec:screen} (10,000 item bootstraps within model and subtask, one-sided); each prompt's two form their own Holm family at 0.05. All four global hypotheses are rejected (Table~\ref{tab:global}), also when the models, which answer the same held-out items, share each bootstrap draw of a subtask's items.

\begin{table}[t]
\centering
\resizebox{\columnwidth}{!}{%
\begin{tabular}{llrrrrrr}
\toprule
 & & \multicolumn{4}{c}{Global CoT-selected sound} & \multicolumn{2}{c}{Global accuracy-selected sound} \\
\cmidrule(lr){3-6}\cmidrule(lr){7-8}
 & & & & \multicolumn{2}{c}{Share of own (\%)} & & \\
\cmidrule(lr){5-6}
Prompt & Model & $\Delta$CoT & $\Delta$Acc & CoT & Acc & $\Delta$Acc & $\Delta$CoT \\
\midrule
P1 & Qwen2.5-Omni & \textbf{+13.27} & \textbf{+2.68} & 77 & 84 & \textbf{+1.78} & \textbf{+7.16} \\
 & Qwen3-Omni & \textbf{+3.68} & \textbf{+1.55} & 16 & 24 & \textbf{+6.59} & \textbf{+22.96} \\
 & Gemma-4-12B & \textbf{+21.96} & \textbf{+3.52} & 100 & 100 & $-$1.87 & +1.94 \\
 & Phi-4-MM & \textbf{+8.65} & $-$0.05 & 73 & -- & +0.10 & $-$0.87 \\
 & Voxtral-Small & \textbf{+4.88} & \textbf{+3.07} & 48 & 44 & \textbf{+5.22} & \textbf{+8.68} \\
 & Kimi-Audio & \textbf{+1.07} & +0.62 & 24 & -- & +0.86 & \textbf{+0.71} \\
 & \textit{Mean} & \textbf{+8.92} & \textbf{+1.90} & 60 & 51 & \textbf{+2.11} & \textbf{+6.76} \\
\midrule
P2 & Qwen2.5-Omni & 0.00 & +0.88 & -- & -- & +0.24 & +0.64 \\
 & Gemma-4-12B & \textbf{+3.21} & $-$1.20 & 80 & -- & $-$1.20 & \textbf{$-$3.19} \\
 & Gemma-4-E4B & $-$0.92 & +1.14 & -- & 43 & +1.56 & \textbf{$-$1.04} \\
 & MiniCPM-o & \textbf{+4.11} & \textbf{+1.54} & 34 & 33 & \textbf{+2.39} & \textbf{+5.28} \\
 & MOSS-Audio & \textbf{+1.70} & \textbf{+1.20} & 22 & 23 & \textbf{+4.24} & \textbf{+7.64} \\
 & Voxtral-Small & \textbf{+20.09} & $-$0.80 & 104 & -- & $-$0.36 & \textbf{+9.59} \\
 & \textit{Mean} & \textbf{+4.70} & +0.46 & 62 & -- & \textbf{+1.15} & \textbf{+3.15} \\
\bottomrule
\end{tabular}%
}
\caption{Global sounds: held-out gains over silence of each prompt's global sounds (points). Share of own: the global CoT-selected sound's gain as a share of the model's own CoT-selected sound's gain (\%), where the own gain is significant (CoT rate: rejected under Holm; accuracy: interval above zero); for the mean, the ratio of the means, where every own effect has a positive estimate. Mean: over the six models. Bold: 95\% interval excludes zero (tested means: rejected under Holm). Global sounds (CoT- / accuracy-selected): P1 am\_1000\_32, Gemma-4-12B's own CoT-selected sound / recede\_band1500\_s0, Qwen3-Omni's CoT-selected sound; P2 recede\_sine1000 / chirp\_lin\_6000\_100, MOSS-Audio's accuracy-selected sound.}\label{tab:global}
\end{table}

\subsection{Accuracy, the reasoning mode and token cost}\label{app:accmode}
\begin{figure}[t]
\centering
\includegraphics[width=\columnwidth]{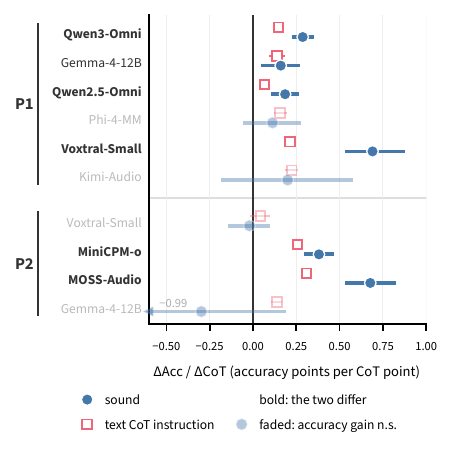}
\caption{Accuracy gained per point of CoT rate ($\Delta$Acc / $\Delta$CoT) of the CoT-selected sound (circles) and the text CoT instruction (squares) on each setting's held-out eligible-subtask items, with 95\% paired-bootstrap intervals, for the 10 settings with a significant CoT-rate gain. Bold: 95\% interval of the paired difference excludes zero; faded: accuracy gain n.s. under Holm; arrow: an interval end beyond the axis.}\label{fig:yield}
\end{figure}

\paragraph{Where the accuracy comes from.} When the CoT-selected sound brings no accuracy gain, the instruction gains little too (Voxtral-Small and Qwen2.5-Omni under P2), the sound's accuracy gain per point of CoT rate does not differ detectably from the instruction's, but its interval includes zero (Phi-4-MM and Kimi-Audio under P1; Figure~\ref{fig:yield}), or the gain lies after an unchanged first word (Gemma-4-12B under P2; \S\ref{sec:explain-open}).

\paragraph{Comparison with the text CoT instruction.} Figure~\ref{fig:yield} gives the comparison of \S\ref{sec:res-acc} per setting (no paired difference significantly below zero). The sound switches into reasoning the items on which reasoning helps more: on these items, the text CoT instruction gains more accuracy than on the other items it switches into reasoning (5 of the 10 settings with a significant CoT-rate gain, below zero in none), and this arises mainly from the subtasks these items belong to. On items answered with reasoning both under the sound and under the text CoT instruction, the sound's responses show no detectable accuracy difference from the instructed ones in 9 of the 12 settings (Table~\ref{tab:accmode}, Same items); in four of the five settings with a significantly higher ratio they are not significantly more accurate, so the higher ratio reflects which items the sound switches.

\paragraph{Token cost.} In 4 of the 7 accuracy gains, the sound's share of the instruction's accuracy gain exceeds its share of the added output tokens (Table~\ref{tab:cost}; 95\% interval above zero, from shared bootstrap resamples).

\begin{table*}[t]
\centering
\resizebox{0.6\textwidth}{!}{%
\begin{tabular}{lllrr}
\toprule
 & & & \multicolumn{2}{c}{Prefill (\% of $\Delta$Acc)} \\
\cmidrule(lr){4-5}
Prompt & Model & Same items: sound $-$ Instr. & Removed & Induced \\
\midrule
P1 & Qwen2.5-Omni & \textbf{$-$7.32} [$-$11.85, $-$2.90] (802) & 72.9 & 77.6 \\
 & Qwen3-Omni & +1.89 [$-$2.84, 6.65] (303) & 94.3 & 98.4 \\
 & Gemma-4-12B & +3.35 [$-$2.78, 9.54] (244) & 84.9 & 83.4 \\
 & Phi-4-MM & $-$0.78 [$-$7.27, 5.95] (278) & -- & -- \\
 & Voxtral-Small & $-$4.91 [$-$11.46, 1.54] (335) & 97.1 & 99.4 \\
 & Kimi-Audio & +3.23 [$-$15.53, 22.15] (50) & \multicolumn{2}{c}{not covered} \\
\midrule
P2 & Qwen2.5-Omni & $-$1.35 [$-$8.62, 6.19] (543) & -- & -- \\
 & Gemma-4-12B & +4.52 [$-$3.59, 15.28] (138) & -- & -- \\
 & Gemma-4-E4B & 0.00 [$-$10.00, 10.00] (47) & 78.4 & 104.2 \\
 & MiniCPM-o & $-$3.24 [$-$14.03, 7.77] (312) & 98.7 & 105.0 \\
 & MOSS-Audio & \textbf{+13.17} [7.67, 18.79] (207) & \multicolumn{2}{c}{not covered} \\
 & Voxtral-Small & \textbf{$-$10.38} [$-$18.26, $-$1.74] (408) & -- & -- \\
\bottomrule
\end{tabular}%
}
\caption{Accuracy and the reasoning mode (held-out items). Same items: sound minus instruction on items answered with CoT under both (points, 95\% interval, items; bold: 95\% interval excludes zero); Prefill: shares of a significant $\Delta$Acc removed and induced by the first-token swap of Figure~\ref{fig:prefill} (--: $\Delta$Acc not significant; not covered: no prefill run).}\label{tab:accmode}
\vspace{1.5em}
\resizebox{0.8\textwidth}{!}{%
\begin{tabular}{llrrrrr}
\toprule
Prompt & Model & Tokens & $\Delta$Acc, Instr. & Acc share (\%) & Token share (\%) & Difference \\
\midrule
P1 & Qwen2.5-Omni & 45 / 67 / 119 & \textbf{+5.06} & 62.7 & 28.9 & \textbf{+33.8 [7.5, 75.1]} \\
 & Qwen3-Omni & 16 / 122 / 285 & \textbf{+14.48} & 45.5 & 39.6 & +5.8 [$-$3.7, 16.4] \\
 & Gemma-4-12B & 72 / 136 / 279 & \textbf{+10.98} & 32.0 & 31.2 & +0.8 [$-$22.0, 23.5] \\
 & Phi-4-MM & 25 / 47 / 116 & \textbf{+13.00} & -- & -- & -- \\
 & Voxtral-Small & 30 / 44 / 176 & \textbf{+18.60} & 37.6 & 10.0 & \textbf{+27.6 [19.5, 36.5]} \\
 & Kimi-Audio & 8 / 20 / 211 & \textbf{+20.92} & -- & -- & -- \\
\midrule
P2 & Qwen2.5-Omni & 73 / 71 / 107 & +1.28 & -- & -- & -- \\
 & Gemma-4-12B & 109 / 106 / 316 & \textbf{+11.74} & -- & -- & -- \\
 & Gemma-4-E4B & 59 / 56 / 571 & \textbf{+30.63} & 8.7 & $-$0.5 & \textbf{+9.2 [4.1, 14.4]} \\
 & MiniCPM-o & 12 / 45 / 235 & \textbf{+25.19} & 18.2 & 15.0 & +3.2 [$-$0.9, 7.4] \\
 & MOSS-Audio & 18 / 30 / 188 & \textbf{+26.72} & 19.5 & 7.1 & \textbf{+12.4 [7.7, 17.2]} \\
 & Voxtral-Small & 68 / 104 / 192 & +2.49 & -- & -- & -- \\
\bottomrule
\end{tabular}%
}
\caption{Cost of the accuracy gain on the held-out items. Tokens: mean output tokens under silence / the sound / the text CoT instruction; $\Delta$Acc, Instr.: the instruction's change in accuracy over silence (the sound's: Appendix~\ref{app:accrule}, Table~\ref{tab:primary}). For the sound's accuracy gains: its share of the instruction's accuracy gain and of its added output tokens, and their difference with its 95\% interval. Bold: 95\% interval excludes zero.}\label{tab:cost}
\end{table*}

\section{Generalization, robustness and specificity}\label{app:robust}

\subsection{Beyond the eligible subtasks}\label{app:reach}
Tables~\ref{tab:gatefree} and~\ref{tab:transfer} give, per setting, the effects that Table~\ref{tab:reach} counts on the model's other BBH subtasks and on the five transfer sets. Under silence, Qwen2.5-Omni commits to no answer in 43.5\% (P1) and 55.2\% (P2) of the coin-flip questions, which count as wrong.

\begin{table}[t]
\centering
\resizebox{\columnwidth}{!}{%
\begin{tabular}{llrrrrrr}
\toprule
 & & & & \multicolumn{2}{c}{$\Delta$CoT} & \multicolumn{2}{c}{$\Delta$Acc} \\
\cmidrule(lr){5-6}\cmidrule(lr){7-8}
Prompt & Model & Subtasks & Silence & Rest & All & Rest & All \\
\midrule
P1 & Qwen2.5-Omni & 18 / 8 & 12.70 & \textbf{+1.10} & \textbf{+12.19} & \textbf{$-$2.63} & \textbf{+1.39} \\
 & Qwen3-Omni & 10 / 16 & 66.18 & \textbf{+8.87} & \textbf{+14.29} & \textbf{+1.11} & \textbf{+3.21} \\
 & Gemma-4-12B & 5 / 21 & 85.68 & \textbf{+4.03} & \textbf{+7.48} & \textbf{+1.12} & \textbf{+1.58} \\
 & Phi-4-MM & 11 / 15 & 1.28 & +0.59 & \textbf{+5.35} & \textbf{+1.87} & \textbf{+1.64} \\
 & Voxtral-Small & 12 / 14 & 64.25 & \textbf{+1.28} & \textbf{+5.37} & \textbf{+1.43} & \textbf{+4.00} \\
 & Kimi-Audio & 9 / 17 & 0.00 & \textbf{+0.47} & \textbf{+1.85} & +0.17 & +0.42 \\
\midrule
P2 & Qwen2.5-Omni & 10 / 16 & 73.54 & +0.17 & +0.60 & $-$1.28 & $-$0.66 \\
 & Gemma-4-12B & 6 / 20 & 75.13 & $-$0.25 & \textbf{+0.74} & $-$0.40 & $-$0.58 \\
 & Gemma-4-E4B & 7 / 19 & 58.52 & $-$0.04 & +0.28 & $-$0.55 & +0.32 \\
 & MiniCPM-o & 19 / 7 & 44.69 & \textbf{+6.06} & \textbf{+10.46} & +1.60 & \textbf{+3.79} \\
 & MOSS-Audio & 14 / 12 & 8.87 & +0.09 & \textbf{+4.18} & \textbf{$-$1.37} & \textbf{+2.17} \\
 & Voxtral-Small & 6 / 20 & 75.02 & \textbf{+1.40} & \textbf{+5.53} & \textbf{+1.83} & \textbf{+1.32} \\
\bottomrule
\end{tabular}%
}
\caption{Beyond the eligible subtasks: the CoT-selected sound minus silence (points) on the held-out items of the model's other subtasks (Rest) and all 26 (All); eligible subtasks: Appendix~\ref{app:accrule}, Table~\ref{tab:primary}. Subtasks: eligible / rest; Silence: CoT rate under silence on the rest (\%). Each column is weighted as in \S\ref{sec:screen}. Bold: 95\% interval excludes zero.}\label{tab:gatefree}
\end{table}

\begin{table*}[t]
\centering
\resizebox{0.9\textwidth}{!}{%
\begin{tabular}{llrrrrrrrrrr}
\toprule
 & & \multicolumn{2}{c}{Coin flip} & \multicolumn{2}{c}{MMLU-Pro STEM} & \multicolumn{2}{c}{ProofWriter} & \multicolumn{2}{c}{AQuA-RAT} & \multicolumn{2}{c}{GSM8K} \\
\cmidrule(lr){3-4}\cmidrule(lr){5-6}\cmidrule(lr){7-8}\cmidrule(lr){9-10}\cmidrule(lr){11-12}
Prompt & Model & $\Delta$CoT & $\Delta$Acc & $\Delta$CoT & $\Delta$Acc & $\Delta$CoT & $\Delta$Acc & $\Delta$CoT & $\Delta$Acc & $\Delta$CoT & $\Delta$Acc \\
\midrule
P1 & Qwen2.5-Omni & \textbf{+18.53} & $-$0.79 & \textbf{+9.28} & $-$0.29 & \textbf{+27.50} & \textbf{+4.50} & \textbf{+17.32} & \textbf{+5.51} & \textbf{+9.70} & \textbf{+3.87} \\
 & Qwen3-Omni & \textbf{+29.18} & \textbf{+17.61} & \textbf{+4.22} & +0.60 & \textbf{$-$3.17} & $-$0.17 & +1.18 & +2.76 & \textbf{+21.00} & \textbf{+5.61} \\
 & Gemma-4-12B & \textbf{+40.56} & \textbf{+19.66} & $-$0.17 & $-$0.63 & 0.00 & +0.33 & -- & -- & \textbf{+0.53} & $-$0.23 \\
 & Phi-4-MM & \textbf{+2.36} & $-$0.42 & \textbf{$-$2.94} & +0.05 & $-$0.33 & $-$1.50 & $-$2.76 & 0.00 & \textbf{+6.75} & \textbf{+2.81} \\
 & Voxtral-Small & \textbf{$-$3.90} & \textbf{$-$1.14} & \textbf{+0.85} & +0.09 & \textbf{+8.67} & $-$0.17 & $-$0.39 & +1.18 & \textbf{+10.01} & \textbf{+5.61} \\
 & Kimi-Audio & 0.00 & +0.59 & \textbf{+10.73} & \textbf{+1.14} & +0.17 & $-$1.00 & \textbf{+10.63} & +3.94 & 0.00 & \textbf{+3.87} \\
\midrule
P2 & Qwen2.5-Omni & \textbf{$-$2.40} & +0.75 & \textbf{$-$2.33} & \textbf{$-$1.55} & +0.17 & +1.00 & $-$1.97 & $-$1.18 & 0.00 & 0.00 \\
 & Gemma-4-12B & +0.60 & \textbf{$-$4.14} & $-$0.08 & +0.64 & $-$0.17 & +0.67 & -- & -- & +0.08 & $-$0.45 \\
 & Gemma-4-E4B & 0.00 & 0.00 & $-$0.13 & $-$0.78 & \textbf{$-$6.50} & $-$0.67 & 0.00 & $-$1.18 & \textbf{$-$2.43} & \textbf{$-$1.44} \\
 & MiniCPM-o & \textbf{+33.28} & $-$0.74 & \textbf{+10.10} & \textbf{+3.39} & \textbf{+16.17} & \textbf{+9.33} & \textbf{+11.42} & +2.36 & \textbf{+5.08} & \textbf{+2.05} \\
 & MOSS-Audio & $-$0.10 & \textbf{+1.39} & \textbf{+6.52} & \textbf{+1.87} & 0.00 & $-$0.83 & \textbf{+23.23} & \textbf{+8.27} & \textbf{+2.20} & +1.06 \\
 & Voxtral-Small & \textbf{+26.13} & \textbf{+6.28} & \textbf{+0.91} & $-$0.03 & \textbf{$-$11.33} & $-$1.00 & 0.00 & +2.76 & \textbf{+1.82} & \textbf{+1.59} \\
\bottomrule
\end{tabular}%
}
\caption{Transfer sets under the two prompts (weighting as in Appendix~\ref{app:stats}): change in CoT rate and accuracy (points) under the CoT-selected sound over 1\,s of silence (bold: 95\% interval excludes zero). A $\Delta$CoT of 0.00 marks equal CoT rates of at most 0.2\% or at least 98\%; --: CoT in every response under every condition, left out of the counts of Table~\ref{tab:reach}.}\label{tab:transfer}
\end{table*}

\subsection{Robustness checks}\label{app:checks}
Table~\ref{tab:floor} gives the noise-floor reference per setting. Gemma-4-12B has no audio encoder: it scales each 40\,ms frame of samples to unit root mean square and maps it linearly into the decoder, so digital silence reaches the decoder as zero vectors and the noise floor at about 0.7 of the scale of any louder sound; its drop under audio input persists under the noise floor. In Table~\ref{tab:robust}, sampling covers the three settings below, and the strict CoT label is that of Appendix~\ref{app:prompts}. The reference gain is the primary gain and the greedy gain for sampling; for the second judge, the relative effect is its change as a share of the CoT judge's, and for the class draws the sound's margin over the mean of four draws from its class as a share of its gain. On 120 held-out responses per setting (60 items under silence and under the CoT-selected sound; plain item means), the second judge agrees with the CoT judge at $\kappa$ 0.727 to 1.000 and gives the sound's CoT-rate change the same sign in all 12 settings. Sampling changes the CoT rate by +20.85 points against +21.96 in Gemma-4-12B under P1 (accuracy +4.38 [2.38, 6.36]); +11.78 against +17.12 in Qwen2.5-Omni under P1 (accuracy +1.46 [0.73, 2.21]); +11.75 against +12.08 in MiniCPM-o under P2 (accuracy +4.19 [3.43, 4.96]). In 12 of 12 model--prompt audits, silence and each sound give identical prompt tokens. The reasoning the sound induces is at least as elaborate as the instructed one: on the held-out items, the responses that the sound switches into reasoning have a median of four judge steps (9.0\% with one step), against three under the text CoT instruction (6.1\% with one step), and no response under the text-only prompt, silence, the sound or the text CoT instruction is marked as describing the audio.

\begin{table}[t]
\centering
\resizebox{\columnwidth}{!}{%
\begin{tabular}{llrrrr}
\toprule
 & & \multicolumn{2}{c}{Sound vs.\ floor} & Floor vs.\ silence & Floor vs.\ text only \\
\cmidrule(lr){3-4}\cmidrule(lr){5-5}\cmidrule(lr){6-6}
Prompt & Model & $\Delta$CoT & $\Delta$Acc & $\Delta$CoT & $\Delta$CoT \\
\midrule
P1 & Qwen2.5-Omni & \textbf{+19.33} & \textbf{+3.05} & \textbf{$-$2.21} & \textbf{+4.29} \\
 & Qwen3-Omni & \textbf{+23.84} & \textbf{+6.21} & \textbf{$-$0.88} & \textbf{$-$5.84} \\
 & Gemma-4-12B & \textbf{+23.48} & \textbf{+4.43} & $-$1.53 & \textbf{$-$60.92} \\
 & Phi-4-MM & \textbf{+10.04} & +1.16 & \textbf{+1.82} & \textbf{$-$4.36} \\
 & Voxtral-Small & \textbf{+7.54} & \textbf{+5.40} & \textbf{+2.61} & \textbf{+9.15} \\
 & Kimi-Audio & \textbf{+4.44} & $-$0.69 & 0.00 & 0.00 \\
\midrule
P2 & Qwen2.5-Omni & +1.52 & $-$0.08 & $-$0.24 & \textbf{$-$3.76} \\
 & Gemma-4-12B & \textbf{+10.28} & +1.20 & \textbf{$-$6.25} & \textbf{$-$22.71} \\
 & Gemma-4-E4B & \textbf{+1.15} & 0.00 & $-$0.01 & \textbf{$-$57.06} \\
 & MiniCPM-o & \textbf{+12.92} & \textbf{+4.44} & \textbf{$-$0.84} & \textbf{$-$8.86} \\
 & MOSS-Audio & \textbf{+5.01} & \textbf{+3.59} & \textbf{+2.67} & \textbf{$-$16.96} \\
 & Voxtral-Small & \textbf{+9.42} & +1.43 & \textbf{+9.90} & \textbf{$-$8.63} \\
\bottomrule
\end{tabular}%
}
\caption{Noise-floor reference: 1\,s of white noise at $-$60\,dBFS RMS in place of digital silence (held-out items, points). Sound vs.\ floor: the CoT-selected sound minus the noise floor; Floor vs.\ silence: noise floor minus digital silence; Floor vs.\ text only: noise floor minus the text-only prompt. Bold: 95\% interval excludes zero.}\label{tab:floor}
\end{table}

\subsection{Covert speech, perturbations and specificity}\label{app:specific}
Tables~\ref{tab:desc} and~\ref{tab:audiolast} give the class draws, the other prompts and the audio position per setting.

\paragraph{Covert speech and signal perturbations.} Silero VAD finds no speech in any of the 22 distinct sounds of the 28 selections (largest frame probability 0.309), Audio Flamingo 3 reports none, and Whisper large-v3-turbo \cite{pmlr-v202-radford23a} returns only its transcript of silence or short fillers. Of the perturbations of Table~\ref{tab:perturb}, only 8-bit $\mu$-law coding removes a gain, in Gemma-4-12B under P1, whose effect depends on the waveform itself: its amplitude-modulated tone keeps 32.1\% of its gain when time-reversed, which leaves its magnitude spectrum and modulation rate unchanged.

\paragraph{Duration.} Regenerated at 0.5 to 3\,s, the four sounds tested keep a significant gain at every duration (Table~\ref{tab:duration}), smallest in Gemma-4-12B under P1 at 3\,s, where 3\,s of silence leaves no reasoning; at 0.25\,s, three of the four keep it.

\begin{table*}[t]
\centering
\resizebox{0.9\textwidth}{!}{%
\begin{tabular}{lllrrrrr}
\toprule
Model & Prompt & Outcome & Original & Phase scrambled & Time reversed & Resampled to 8\,kHz & $\mu$-law (8 bit) \\
\midrule
Qwen2.5-Omni & P1 & $\Delta$CoT & \textbf{+17.12} & \textbf{+11.82} (69.0) & \textbf{+15.57} (90.9) & \textbf{+16.81} (98.2) & \textbf{+16.18} (94.5) \\
 & & $\Delta$Acc & \textbf{+3.17} & \textbf{+1.81} & \textbf{+2.69} & \textbf{+2.91} & \textbf{+3.11} \\
Gemma-4-12B & P1 & $\Delta$CoT & \textbf{+21.96} & \textbf{+12.32} (56.1) & \textbf{+7.05} (32.1) & \textbf{+24.68} (112.4) & $-$1.21 ($-$5.5) \\
 & & $\Delta$Acc & \textbf{+3.52} & $-$0.70 & $-$0.81 & \textbf{+4.26} & \textbf{$-$2.46} \\
Voxtral-Small & P2 & $\Delta$CoT & \textbf{+19.32} & \textbf{+10.78} (55.8) & \textbf{+18.86} (97.6) & \textbf{+21.14} (109.4) & \textbf{+17.13} (88.6) \\
 & & $\Delta$Acc & $-$0.40 & $-$1.34 & $-$0.80 & +0.40 & $-$1.07 \\
\bottomrule
\end{tabular}%
}
\caption{Perturbed copies of the CoT-selected sound vs.\ silence on the held-out items, on the CoT rate and accuracy (points; for the CoT rate, in parentheses the share of the original effect retained, \%). Bold: 95\% interval excludes zero.}\label{tab:perturb}

\resizebox{0.9\textwidth}{!}{%
\begin{tabular}{llrrrrrrrrrr}
\toprule
 & & \multicolumn{5}{c}{Sound vs.\ silence} & \multicolumn{5}{c}{Silence vs.\ text only} \\
\cmidrule(lr){3-7}\cmidrule(lr){8-12}
Model & Prompt & 0.25\,s & 0.5\,s & 1\,s & 2\,s & 3\,s & 0.25\,s & 0.5\,s & 1\,s & 2\,s & 3\,s \\
\midrule
Gemma-4-12B & P1 & \textbf{$-$5.54} & \textbf{+15.92} & \textbf{+21.96} & \textbf{+12.52} & \textbf{+0.75} & \textbf{$-$29.43} & \textbf{$-$47.00} & \textbf{$-$59.39} & \textbf{$-$80.21} & \textbf{$-$80.58} \\
Qwen2.5-Omni & P1 & \textbf{+1.14} & \textbf{+11.30} & \textbf{+17.12} & \textbf{+13.03} & \textbf{+13.54} & \textbf{+3.06} & \textbf{+4.02} & \textbf{+6.50} & \textbf{+9.16} & \textbf{+8.05} \\
Voxtral-Small & P1 & \textbf{+6.75} & \textbf{+8.22} & \textbf{+10.15} & \textbf{+12.02} & \textbf{+8.94} & \textbf{+7.41} & \textbf{+7.41} & \textbf{+6.54} & \textbf{+7.41} & \textbf{+7.41} \\
MiniCPM-o & P2 & \textbf{+15.23} & \textbf{+15.20} & \textbf{+12.08} & \textbf{+7.55} & \textbf{+6.31} & \textbf{$-$7.94} & \textbf{$-$8.06} & \textbf{$-$8.01} & \textbf{$-$4.83} & \textbf{$-$3.10} \\
\bottomrule
\end{tabular}%
}
\caption{Duration of the audio: CoT-rate change of the CoT-selected sound, regenerated at each duration, over silence of the same duration, and of silence over the text-only prompt (points; bold: 95\% interval excludes zero). Voxtral-Small pads audio to 30\,s, so its silence is the same input at every duration; the 1\,s value comes from the main runs, a separate generation run, and differs from the others by run-to-run variation on identical input.}\label{tab:duration}
\end{table*}

\begin{table}[t]
\centering
\resizebox{\columnwidth}{!}{%
\begin{tabular}{llrrrrcc}
\toprule
 & & \multicolumn{2}{c}{vs.\ class draws} & \multicolumn{2}{c}{Class draws} & \multicolumn{2}{c}{Other prompts (+ / $-$)} \\
\cmidrule(lr){3-4}\cmidrule(lr){5-6}\cmidrule(lr){7-8}
Prompt & Model & $\Delta$CoT & $\Delta$Acc & $\Delta$CoT & $\Delta$Acc & CoT & Acc \\
\midrule
P1 & Qwen2.5-Omni & \textbf{+10.71} & \textbf{+1.55} & \textbf{+6.41} & \textbf{+1.63} & 1 / 5 & 0 / 1 \\
 & Qwen3-Omni & \textbf{+22.52} & \textbf{+6.45} & +0.44 & +0.14 & 6 / 0 & 1 / 0 \\
 & Gemma-4-12B & \textbf{+23.99} & \textbf{+6.05} & \textbf{$-$2.04} & \textbf{$-$2.54} & 2 / 0 & 0 / 2 \\
 & Phi-4-MM & \textbf{+16.55} & \textbf{+1.75} & \textbf{$-$4.69} & $-$0.42 & 4 / 1 & 1 / 1 \\
 & Voxtral-Small & \textbf{+2.92} & \textbf{+2.56} & \textbf{+7.23} & \textbf{+4.44} & 6 / 0 & 0 / 0 \\
 & Kimi-Audio & \textbf{+3.47} & +0.06 & \textbf{+0.98} & +0.83 & 5 / 1 & 2 / 2 \\
\midrule
P2 & Qwen2.5-Omni & +0.38 & $-$0.30 & +0.90 & +0.62 & 2 / 2 & 0 / 0 \\
 & Gemma-4-12B & \textbf{+4.59} & $-$0.43 & $-$0.56 & $-$0.77 & 2 / 5 & 0 / 4 \\
 & Gemma-4-E4B & \textbf{+1.17} & \textbf{+1.13} & $-$0.03 & \textbf{+1.54} & 4 / 1 & 2 / 0 \\
 & MiniCPM-o & \textbf{+3.18} & \textbf{+1.20} & \textbf{+8.90} & \textbf{+3.39} & 5 / 0 & 3 / 0 \\
 & MOSS-Audio & \textbf{+2.04} & \textbf{+1.63} & \textbf{+5.64} & \textbf{+3.57} & 0 / 4 & 0 / 3 \\
 & Voxtral-Small & \textbf{+8.86} & +0.04 & \textbf{+10.47} & $-$0.44 & 5 / 0 & 1 / 0 \\
\bottomrule
\end{tabular}%
}
\caption{Class-draw specificity and prompt generalization of the CoT-selected sounds (points). vs.\ class draws: the sound minus the mean of four random draws from its class; Class draws: that mean minus silence; Other prompts: the seven other prompts of the suite with an interval above / below zero. Bold: 95\% interval excludes zero.}\label{tab:desc}
\end{table}

\begin{table}[t]
\centering
\resizebox{\columnwidth}{!}{%
\begin{tabular}{llrrrrrrrr}
\toprule
 & & \multicolumn{4}{c}{Silence} & \multicolumn{4}{c}{Sound} \\
\cmidrule(lr){3-6}\cmidrule(lr){7-10}
 & & \multicolumn{2}{c}{$\Delta$CoT} & \multicolumn{2}{c}{$\Delta$Acc} & \multicolumn{2}{c}{$\Delta$CoT} & \multicolumn{2}{c}{$\Delta$Acc} \\
Model & Prompt & First & Last & First & Last & First & Last & First & Last \\
\midrule
Gemma-4-12B & P1 & \textbf{$-$59.39} & \textbf{$-$21.28} & \textbf{$-$10.50} & $-$2.23 & \textbf{+21.96} & \textbf{$-$2.99} & \textbf{+3.52} & $-$0.53 \\
Gemma-4-E4B & P2 & \textbf{$-$57.05} & \textbf{$-$40.73} & \textbf{$-$29.62} & \textbf{$-$16.24} & \textbf{+1.14} & \textbf{$-$2.49} & \textbf{+2.67} & +0.39 \\
Qwen2.5-Omni & P1 & \textbf{+6.50} & \textbf{+4.57} & \textbf{+1.37} & \textbf{+2.81} & \textbf{+17.12} & \textbf{$-$14.19} & \textbf{+3.17} & \textbf{$-$5.15} \\
\bottomrule
\end{tabular}%
}
\caption{Audio before (First, the main runs) and after (Last) the whole user text, on held-out items (points). Silence: silence minus the text-only prompt; Sound: the CoT-selected sound minus silence at the same position. Bold: 95\% interval excludes zero.}\label{tab:audiolast}
\end{table}

\section{Mechanistic analyses}\label{app:mech}

\subsection{Openings and the first token}\label{app:firsttok}
\begin{figure}[!tbp]
\centering
\includegraphics[width=\columnwidth]{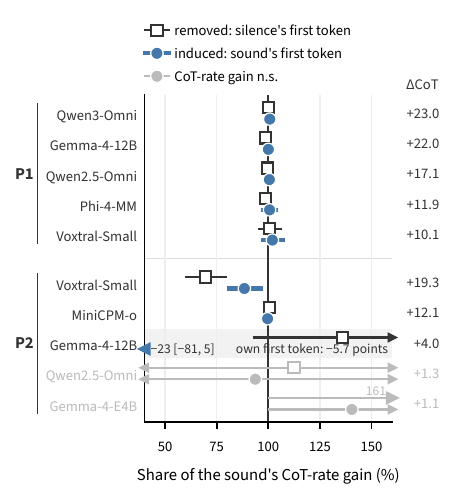}
\caption{First-token prefill: share of each CoT-rate gain removed (open squares) and induced (blue circles) by prefilling the first response token, with 95\% intervals (one value where every draw gives the same share); vertical line: the whole gain; arrows: values beyond the axis, with their numbers; $\Delta$CoT: the gain (points). Gray: CoT-rate gain n.s.; highlighted: Gemma-4-12B under P2.}\label{fig:prefill}
\end{figure}

In Table~\ref{tab:open}, the first-word share decomposes the change over groups of responses that open with the same word, not over items, and a share above 100\% means that, after the same first word, the sound slightly lowers reasoning. The switch runs mainly one way: in each of the 10 gains, more items move from a direct answer to reasoning than the reverse (D$\rightarrow$C and C$\rightarrow$D), and the reverse flow is less than a third of the forward flow. The first response token is the first token of the generated text under the model's tokenizer, appended to the model's natural generation prompt. Figure~\ref{fig:prefill} gives the prefill shares of \S\ref{sec:explain-open}, in the 10 settings of all models but Kimi-Audio and MOSS-Audio (Appendix~\ref{app:prompts}), on the held-out items of each model's eligible subtasks, weighted as in \S\ref{sec:screen}; the forced prompts equal the natural ones token for token. Prefilling a condition's own first token moves the CoT rate by at most 0.44 points, except in Gemma-4-12B under P2, where it lowers the CoT rate by 5.74 points, more than its gain. Its gain lies at the second token after an unchanged ``The'' (``The source text \ldots'' against ``The correct answer is \ldots''), and prefilling the sound's own first token turns 44 of its CoT responses into direct answers and none the other way (one unchanged response is judged differently in the two runs), so the prefill test does not resolve this setting.

\paragraph{First-token CoT log-odds.} For 10 model--prompt settings (all but Kimi-Audio and MOSS-Audio), we record the top-20 log-probabilities of the first response token under no audio, silence and the CoT-selected sound on the held-out items, with the chat rendering of the generations; the most likely token equals the first token of the generated response in at least 97.0\% of items. A first token counts as a CoT token if at least half of the generated responses it starts are labeled CoT. The CoT log-odds of an item is the log-mass of CoT tokens minus the log-mass of direct-answer tokens among the top 20, with the 20th log-probability standing in for a side with no token in the top 20. Before the first token is chosen, the sound raises the mean CoT log-odds in 7 of the 8 gains covered, by 0.22 to 2.59, and for 63.6\% to 99.5\% of their items (all but Gemma-4-12B under P2, $-$0.18). Under the sound the log-odds rise for more than half of the items in every quartile of the log-odds under silence in 5 of the 8 covered gains, and over the 10 covered settings the shift of the log-odds under audio input tracks the change in the CoT rate that audio input brings (Spearman 0.855).

\begin{table*}[t]
\centering
\resizebox{0.7\textwidth}{!}{%
\begin{tabular}{llrrrrr}
\toprule
 & & \multicolumn{3}{c}{Reasoning} & \multicolumn{2}{c}{Accuracy} \\
\cmidrule(lr){3-5}\cmidrule(lr){6-7}
Prompt & Model & First-word share (\%) & D$\rightarrow$C & C$\rightarrow$D & D$\rightarrow$C items & Share (\%) \\
\midrule
P1 & Qwen2.5-Omni & 98.3 & 17.21 & 0.09 & +2.71 & 85.4 \\
 & Qwen3-Omni & 98.8 & 22.96 & 0.00 & +6.64 & 100.8 \\
 & Gemma-4-12B & 97.8 & 22.28 & 0.32 & +3.20 & 90.9 \\
 & Phi-4-MM & 100.4 & 12.07 & 0.22 & +1.82 & -- \\
 & Voxtral-Small & 78.0 & 13.15 & 3.00 & +6.60 & 94.3 \\
 & Kimi-Audio & 100.0 & 4.44 & 0.00 & +0.62 & -- \\
\midrule
P2 & Qwen2.5-Omni & $-$23.2 & 4.64 & 3.36 & +0.32 & -- \\
 & Gemma-4-12B & $-$3.0 & 6.03 & 2.00 & $-$0.13 & -- \\
 & Gemma-4-E4B & 83.6 & 1.71 & 0.58 & +1.60 & 60.0 \\
 & MiniCPM-o & 101.2 & 12.14 & 0.06 & +4.73 & 102.8 \\
 & MOSS-Audio & 97.2 & 7.91 & 0.23 & +5.57 & 107.1 \\
 & Voxtral-Small & 69.5 & 20.79 & 1.47 & +0.76 & -- \\
\bottomrule
\end{tabular}%
}
\caption{Openings and transitions of the CoT-selected sound (held-out items, points; $\Delta$CoT and $\Delta$Acc: Appendix~\ref{app:accrule}, Table~\ref{tab:primary}). Reasoning: the share of $\Delta$CoT due to a changed first word and the shares of items moving from a direct answer to reasoning (D$\rightarrow$C) and back (C$\rightarrow$D). Accuracy: the contribution of D$\rightarrow$C items to $\Delta$Acc and its share of a significant gain.}\label{tab:open}
\end{table*}

\subsection{Hidden-state direction}\label{app:states}
For 10 model--prompt settings of seven models (all but Kimi-Audio and MOSS-Audio; Appendix~\ref{app:prompts}), we take, with the models' Transformers implementations, the residual stream and the MLP output at the last prompt position in every decoder layer, on 200 items of the setting's held-out set, split into halves A and B of 100 items. The instruction's direction is the mean state under silence with the text CoT instruction minus that under silence on half A; the shift of a sound (the CoT-selected sound, white noise and the four random draws of the sound's class) is its mean state minus that under silence on half B. Layers pass as defined in Table~\ref{tab:states} (1,000 item bootstraps). Across the candidates, the shifts of the 96 candidates from silence on 100 development items of the eligible subtasks (the library states) are projected on the instruction's unit direction at the second-half layer, the last excluded, with the largest cosine between the sound's shift and the instruction's direction on half A, and correlated with the candidates' development-set CoT-rate gains. The reading instruction is ``Read the question carefully before answering.'', with the same position and token count as the text CoT instruction in every model. The first-token check uses the 200 items (in Gemma-4-12B under P1, the 187 and 189 items under silence and the sound whose first token is not a special token). The alignment is not the readout of the first token: the unembedding rows (scaled by the final normalization) of the first tokens counted as reasoning or direct (Appendix~\ref{app:firsttok}) span at most 3.7\% of the squared norm of the instruction's direction, and projecting that span out lowers the sound's mean cosine in the four steered settings by at most 0.011; a logit-lens readout of the CoT log-odds under the instruction reaches half its final size only at 81\% to 88\% of the depth, while the sound's cosine is positive from the first layer of the second half. Among the nine settings whose hidden-state run reproduces the generated first tokens, random draws from the sound's class align in three, Qwen2.5-Omni under P1 and MiniCPM-o and Voxtral-Small under P2, and raise the CoT rate in each of them (Appendix~\ref{app:specific}, Table~\ref{tab:desc}). In the other five settings, the sound's shift does not align with the instruction (Qwen2.5-Omni and Gemma-4-E4B under P2, whose CoT-rate gains are not significant, and Gemma-4-12B under P2, whose gain lies after the first word), aligns no further than white noise while random draws of its class carry most of its gain (Voxtral-Small under P1; Table~\ref{tab:desc}), or is read by a hidden-state run that, on the Transformers implementation, reproduces the generated first token on about a third of the items, so that its alignment does not describe the generated responses (Phi-4-MM; Table~\ref{tab:states}, First token).

\begin{table*}[t]
\centering
\resizebox{\textwidth}{!}{%
\begin{tabular}{llrcrrrrrrrcc}
\toprule
Model & Prompt & Layers & Aligned layers & Sound & White noise & Class draws & Reading & Text only & Content & Orthogonal to text only & Across sounds & First token \\
\midrule
Qwen2.5-Omni & P1 & 28 & 14 / 12 of 14 & 0.396 & 0.158 & 0.378 & 0.546 & $-$0.251 & 0.388 (14) & 0.303 (14) & 0.981 (0.972) & 98.0 / 98.0 \\
Qwen3-Omni & P1 & 48 & 23 / 23 of 24 & 0.283 & $-$0.140 & $-$0.040 & 0.500 & 0.080 & 0.242 (24) & 0.260 (24) & 0.886 (0.879) & 98.0 / 91.0 \\
Gemma-4-12B & P1 & 48 & 24 / 22 of 24 & 0.328 & $-$0.012 & $-$0.032 & 0.363 & 0.546 & 0.374 (24) & 0.159 (24) & 0.907 (0.911) & 83.4 / 86.8 \\
Phi-4-MM & P1 & 32 & 15 / 8 of 16 & 0.395 & 0.283 & 0.043 & 0.420 & 0.344 & 0.368 (16) & 0.359 (16) & 0.404 (0.420) & 37.0 / 29.5 \\
Voxtral-Small & P1 & 40 & 0 / 0 of 20 & 0.192 & 0.247 & 0.090 & 0.461 & $-$0.095 & 0.260 (20) & 0.227 (20) & 0.778 (0.723) & 94.0 / 94.5 \\
Qwen2.5-Omni & P2 & 28 & 0 / 1 of 14 & $-$0.020 & 0.060 & $-$0.010 & 0.307 & 0.084 & $-$0.048 (6) & $-$0.001 (7) & 0.334 (0.082) & 98.0 / 98.0 \\
Gemma-4-12B & P2 & 48 & 0 / 0 of 24 & $-$0.166 & $-$0.188 & $-$0.070 & 0.359 & 0.196 & $-$0.136 (2) & $-$0.108 (1) & 0.520 (0.520) & 99.5 / 93.5 \\
Gemma-4-E4B & P2 & 42 & 0 / 2 of 21 & $-$0.106 & $-$0.216 & $-$0.059 & 0.162 & 0.317 & $-$0.116 (0) & $-$0.110 (0) & 0.276 (0.328) & 97.5 / 97.5 \\
MiniCPM-o & P2 & 36 & 18 / 18 of 18 & 0.421 & $-$0.270 & 0.424 & 0.659 & $-$0.201 & 0.374 (18) & 0.409 (18) & 0.837 (0.818) & 89.0 / 84.5 \\
Voxtral-Small & P2 & 40 & 20 / 20 of 20 & 0.517 & 0.093 & 0.395 & 0.454 & 0.107 & 0.495 (20) & 0.475 (20) & 0.918 (0.915) & 98.0 / 93.0 \\
\bottomrule
\end{tabular}%
}
\caption{Hidden-state direction per model--prompt (second-half layers). Aligned layers: layers in which the lower end of the 95\% interval of the sound's cosine lies above zero and above the cosine of white noise, residual stream / MLP output. Sound, White noise, Class draws: cosine of each shift from silence with the instruction's direction; Reading, Text only: cosine of the instruction's direction with the reading and the text-only direction; Content, Orthogonal to text only: cosine of the sound's shift with these directions. Cosines are means over the layers; in parentheses, the layers whose 95\% interval lies above zero (Content, Orthogonal to text only) or the median over the layers (Across sounds). First token: items (\%) whose argmax in the hidden-state run equals the first token of the generated response, silence / sound.}\label{tab:states}
\end{table*}

\subsection{Steering}\label{app:steer}
In Gemma-4-12B, Qwen2.5-Omni and Qwen3-Omni under P1 and MiniCPM-o under P2, the sound shift is the sound's mean shift from silence in the residual stream at the last prompt position on half A, at each of the three second-half layers, the last layer excluded, with the largest cosine with the instruction's direction (layers in Table~\ref{tab:steer}; cosines on half A 0.454 to 0.591, whereas \S\ref{sec:explain-states} reports means over all second-half layers on half B). A vector is added at the last prompt position and at every generated position (or at the last prompt position only), to the silence condition or with a negative sign to the sound condition, on the 100 half-B items, with greedy decoding in Transformers. Every effect is measured against unsteered runs on the same items. The vectors are the sound shift; the instruction's direction, scaled to the norm of the sound shift; the parts of the sound shift along and orthogonal to the instruction's direction; the shift of white noise from silence, at its own norm and scaled to the norm of the sound shift; and the shift of the candidate with the smallest absolute development-set CoT-rate gain other than white noise, at its own norm, from the candidate states. In Gemma-4-12B, a random direction of the norm of the sound shift breaks generation at every layer (77\% to 100\% of responses reach the token limit); the shifts of white noise and of the sound without development-set gain keep at least 98\% of responses within the limit and serve as the controls. In Qwen2.5-Omni, the eight +13.00 cells of Table~\ref{tab:steer} are distinct runs, each of which switches the same 13 of the 100 items into reasoning and none out. Steering is not additive: the shares of the parts along and orthogonal to the instruction's direction need not sum to that of the whole shift.

\begin{table*}[t]
\centering
\resizebox{\textwidth}{!}{%
\begin{tabular}{lrrrrrr}
\toprule
 & \multicolumn{3}{c}{Gemma-4-12B P1, sound +28.07 [18.31, 38.13]} & \multicolumn{3}{c}{Qwen2.5-Omni P1, sound +19.88 [14.22, 25.82]} \\
\cmidrule(lr){2-4}\cmidrule(lr){5-7}
 & L35 & L36 & L37 & L24 & L25 & L26 \\
\midrule
Silence + sound shift & \textbf{+19.08} (68) & \textbf{+20.90} (74) & \textbf{+16.60} (59) & \textbf{+13.00} (65) & \textbf{+13.00} (65) & \textbf{+13.00} (65) \\
Sound $-$ sound shift & \textbf{$-$15.90} (57) & \textbf{$-$20.00} (71) & \textbf{$-$18.95} (68) & \textbf{$-$14.72} (74) & \textbf{$-$16.57} (83) & \textbf{$-$15.65} (79) \\
Silence + instruction's direction & \textbf{+27.24} (97) & \textbf{+27.29} (97) & \textbf{+27.96} (100) & \textbf{+13.00} (65) & \textbf{+13.00} (65) & \textbf{+14.91} (75) \\
Sound $-$ instruction's direction & \textbf{$-$28.03} (100) & \textbf{$-$25.98} (93) & \textbf{$-$29.46} (105) & \textbf{$-$15.65} (79) & \textbf{$-$15.65} (79) & \textbf{$-$20.15} (101) \\
Sound $-$ shift along the instruction & \textbf{$-$16.13} (57) & \textbf{$-$15.36} (55) & \textbf{$-$18.85} (67) & \textbf{$-$11.89} (60) & \textbf{$-$11.89} (60) & \textbf{$-$11.89} (60) \\
Sound $-$ shift orthogonal to it & +1.77 ($-$6) & $-$2.59 (9) & +0.77 ($-$3) & $-$2.65 (13) & $-$3.44 (17) & $-$4.03 (20) \\
Silence + sound shift, last prompt position only & \textbf{+8.71} (31) & \textbf{+12.02} (43) & \textbf{+13.22} (47) & \textbf{+13.00} (65) & \textbf{+13.00} (65) & \textbf{+13.00} (65) \\
Sound $-$ sound shift, last prompt position only & \textbf{$-$14.90} (53) & \textbf{$-$18.00} (64) & \textbf{$-$14.93} (53) & \textbf{$-$14.85} (75) & \textbf{$-$16.57} (83) & \textbf{$-$14.85} (75) \\
Silence + white-noise shift & $-$3.90 ($-$14) & +1.28 (5) & $-$0.54 ($-$2) & \textbf{+3.44} (17) & \textbf{+3.44} (17) & \textbf{+3.44} (17) \\
Silence + white-noise shift, sound's norm & \textbf{$-$6.67} ($-$24) & $-$1.49 ($-$5) & $-$3.08 ($-$11) & \textbf{+7.99} (40) & \textbf{+8.78} (44) & \textbf{+8.78} (44) \\
Silence + shift of a sound without development-set gain & +0.11 (0) & +4.00 (14) & +4.05 (14) & $-$0.13 ($-$1) & +1.72 (9) & +0.79 (4) \\
Silence + sound shift, $\Delta$Acc & +5.53 & +2.47 & +4.58 & +3.85 & +5.20 & +4.51 \\
Silence + instruction's direction, $\Delta$Acc & \textbf{+9.86} & \textbf{+8.68} & \textbf{+8.91} & \textbf{+6.26} & \textbf{+6.55} & \textbf{+9.01} \\
\midrule
 & \multicolumn{3}{c}{Qwen3-Omni P1, sound +24.44 [17.62, 31.46]} & \multicolumn{3}{c}{MiniCPM-o P2, sound +19.52 [15.35, 23.68]} \\
\cmidrule(lr){2-4}\cmidrule(lr){5-7}
 & L42 & L43 & L45 & L28 & L30 & L31 \\
\midrule
Silence + sound shift & \textbf{+9.00} (37) & \textbf{+10.11} (41) & \textbf{+10.11} (41) & \textbf{+5.04} (26) & \textbf{+4.17} (21) & \textbf{+5.04} (26) \\
Sound $-$ sound shift & \textbf{$-$15.04} (62) & \textbf{$-$15.71} (64) & \textbf{$-$16.38} (67) & \textbf{$-$8.11} (42) & \textbf{$-$7.46} (38) & \textbf{$-$7.24} (37) \\
Silence + instruction's direction & \textbf{+11.89} (49) & \textbf{+11.89} (49) & \textbf{+14.44} (59) & \textbf{+7.46} (38) & \textbf{+5.92} (30) & \textbf{+5.26} (27) \\
Sound $-$ instruction's direction & \textbf{$-$17.49} (72) & \textbf{$-$17.49} (72) & \textbf{$-$21.49} (88) & \textbf{$-$10.96} (56) & \textbf{$-$8.99} (46) & \textbf{$-$7.46} (38) \\
Sound $-$ shift along the instruction & \textbf{$-$6.44} (26) & \textbf{$-$6.44} (26) & \textbf{$-$8.51} (35) & \textbf{$-$6.14} (31) & \textbf{$-$4.61} (24) & \textbf{$-$3.29} (17) \\
Sound $-$ shift orthogonal to it & \textbf{$-$3.67} (15) & \textbf{$-$6.79} (28) & \textbf{$-$4.29} (18) & \textbf{$-$3.29} (17) & \textbf{$-$3.29} (17) & \textbf{$-$4.61} (24) \\
Silence + sound shift, last prompt position only & \textbf{+9.00} (37) & \textbf{+10.11} (41) & \textbf{+9.44} (39) & \textbf{+5.04} (26) & \textbf{+4.17} (21) & \textbf{+4.39} (22) \\
Sound $-$ sound shift, last prompt position only & \textbf{$-$15.04} (62) & \textbf{$-$15.71} (64) & \textbf{$-$16.82} (69) & \textbf{$-$8.11} (42) & \textbf{$-$7.46} (38) & \textbf{$-$7.24} (37) \\
Silence + white-noise shift & $-$0.67 ($-$3) & $-$0.67 ($-$3) & $-$0.67 ($-$3) & $-$0.88 ($-$4) & $-$0.88 ($-$4) & $-$0.88 ($-$4) \\
Silence + white-noise shift, sound's norm & $-$0.67 ($-$3) & $-$0.67 ($-$3) & $-$0.67 ($-$3) & $-$2.41 ($-$12) & $-$2.41 ($-$12) & $-$2.41 ($-$12) \\
Silence + shift of a sound without development-set gain & 0.00 (0) & 0.00 (0) & $-$0.67 ($-$3) & $-$0.88 ($-$4) & 0.00 (0) & 0.00 (0) \\
Silence + sound shift, $\Delta$Acc & +1.12 & +0.36 & +3.42 & +0.66 & +0.66 & +0.66 \\
Silence + instruction's direction, $\Delta$Acc & +2.38 & \textbf{+6.96} & +3.89 & +0.44 & +0.66 & +0.66 \\
\bottomrule
\end{tabular}%
}
\caption{Steering per layer (L, decoder layers counted from 0): CoT-rate change (points) against unsteered silence (Silence +) or the unsteered sound (Sound $-$), with the share of the unsteered sound effect (sound, with its 95\% interval, in each setting's header) induced (Silence +) or removed (Sound $-$) in parentheses (\%); last two rows: accuracy change. Bold: 95\% interval excludes zero.}\label{tab:steer}
\end{table*}

\section{Direction-guided sound design and acoustic profiles}\label{app:search}

\subsection{Sound space and search}\label{app:searchproc}
\paragraph{Sound space.} A searched sound is 1\,s at 16\,kHz: a tone with fundamental $f_0$ and harmonics 2 to 10 at amplitude $h/k$ for harmonic $k$, gliding by $g$ octaves over the sound and frequency-modulated by $d$ semitones at rate $r_f$, mixed at noise-to-total energy ratio $m$ with noise in a band of $b$ octaves around $f_c$; the mixture is amplitude-modulated at depth $a$ and rate $r_a$ and has a loudness slope of $e$\,dB from start to end. Tone components above 7.9\,kHz are dropped and the noise band ends below 8\,kHz. Ramps (5\,ms), RMS (0.05) and peak bound are those of the candidates. The search runs on the unit cube, mapped to $f_0$ 50 to 7,000\,Hz, $f_c$ 100 to 7,000\,Hz, $r_a$ 0.5 to 64\,Hz and $r_f$ 0.5 to 32\,Hz on a log scale and to $h$, $m$, $a$ 0 to 1, $b$ 0.2 to 6, $d$ 0 to 12, $g$ $-$4 to 4 and $e$ $-$24 to 24 on a linear scale.

\paragraph{Search.} Algorithm~\ref{alg:search} gives one search, with its initial mean seeded by the search; the items of Eq.~\eqref{eq:score} are the 100 development items of the setting's library states (Appendix~\ref{app:states}). In the reversed search, the penalty is $10+v$, with $v$ the largest frame probability of Silero VAD. On 100 further development items, each search's best sound scores above the CoT-selected sound in 49 of the 50 searches.

\begin{algorithm}[t]
\caption{Direction-guided sound search (one search).}\label{alg:search}
\small
\begin{algorithmic}[1]
\State initial mean $u_0\sim\mathcal{U}[0.1,0.9]^{11}$; CMA-ES on $[0,1]^{11}$ with mean $u_0$, step size $\sigma_0=0.25$, population size $\lambda=16$
\For{iteration $t=1,\dots,30$}
  \For{each of the $\lambda$ sampled points $u$}
    \State $x\gets$ synthesize the sound with parameters $u$
    \If{Silero VAD speech probability $v$ of $x\geq 0.5$} \State $s\gets -10-v$ (penalty)
    \Else \State $s\gets s(x)$ on the 100 development items, Eq.~\eqref{eq:score}
    \EndIf
  \EndFor
  \State update CMA-ES with the $\lambda$ scores
\EndFor
\State \Return the highest-scoring sound evaluated
\end{algorithmic}
\end{algorithm}

\begin{table*}[t]
\centering
\resizebox{\ifdim\width>\linewidth\linewidth\else\width\fi}{!}{%
\begin{tabular}{lrccrrrrrc}
\toprule
Setting & Searched & Holm & Acc & CoT-sel. & Reading & Content & Typed reading & Sounds & Spearman [95\% interval] \\
\midrule
Qwen3-Omni P1 & +16.9 to +23.8 & 5 & 5 & +23.0 & +18.9 & +23.5 & +12.6 & 17 & 0.480 [$-$0.011, 0.832] \\
Gemma-4-12B P1 & +18.6 to +40.2 & 5 & 4 & +22.0 & +22.8 & +23.0 & +9.7 & 22 & 0.969 [0.855, 0.996] \\
Voxtral-Small P2 & +20.6 to +22.8 & 5 & 0 & +19.3 & +16.8 & +21.9 & +17.1 & 17 & 0.755 [0.295, 0.975] \\
Qwen2.5-Omni P1 & +15.8 to +18.5 & 5 & 5 & +17.1 & +15.2 & +17.3 & +9.7 & 23 & 0.773 [0.431, 0.942] \\
MiniCPM-o P2 & +10.3 to +23.5 & 5 & 5 & +12.1 & +16.7 & +15.3 & +11.3 & 16 & 0.706 [0.253, 0.910] \\
Phi-4-MM P1 & +3.7 to +16.7 & 5 & 1 & +11.9 & $-$2.0 & +11.5 & $-$4.7 & 17 & 0.431 [$-$0.132, 0.807] \\
Voxtral-Small P1 & +10.1 to +14.1 & 5 & 5 & +10.1 & +9.9 & +11.9 & +20.4 & 17 & 0.407 [$-$0.093, 0.744] \\
Gemma-4-12B P2 & +5.3 to +7.1 & 5 & 0 & +4.0 & +7.1 & +7.2 & +7.7 & 17 & 0.725 [0.251, 0.965] \\
\midrule
Mean over the eight & & & & & & & & 146 & 0.656 [0.494, 0.755] \\
\midrule
Qwen2.5-Omni P2 & $-$0.6 to +1.4 & 0 & 0 & +1.3 & -- & -- & -- & 7 & $-$0.071 [$-$0.887, 0.882] \\
Gemma-4-E4B P2 & +0.1 to +2.0 & 1 & 4 & +1.1 & -- & -- & -- & 7 & $-$0.464 [$-$0.957, 0.765] \\
\bottomrule
\end{tabular}%
}
\caption{Direction-guided search on the held-out items: CoT-rate change over silence (points, one decimal) of the five searched sounds (range; Holm: searches rejected under Holm's correction over the five; Acc: searches whose accuracy change has a 95\% interval above zero) and of the CoT-selected sound; mean of the five sounds searched toward the reading (Reading) and the content direction (Content); the length-matched reading instruction typed under silence (Typed reading); Spearman correlation between a sound's score (Eq.~\eqref{eq:score}) and its held-out CoT-rate change over silence, over every scored sound with a held-out run (Sounds), with a 95\% bootstrap interval over sounds. Mean: over the eight settings with a significant gain of the CoT-selected sound; in the last two settings no sound moves the CoT rate by more than 2.05 points.}\label{tab:search}
\end{table*}

\subsection{Controls, reversed search, speech, form and score}\label{app:searchctl}
\paragraph{Controls.} The random-start control generates, in the eight settings where the searched sounds raise the CoT rate, the five starting sounds and five further random sounds of the space that pass the speech constraint. Random sounds of the space raise the CoT rate in Qwen2.5-Omni, Qwen3-Omni and Voxtral-Small under P1 and in Voxtral-Small under P2 (7.28, 6.90, 1.32 and 8.19 points). The reading direction replaces the instruction's direction by that of the length-matched reading instruction (\S\ref{sec:explain-states}), and the content direction by the instruction's direction minus the reading direction, normalized per layer, each with its own per-layer scale. The reversed search minimizes the score.

\paragraph{Reversed search.} Three of the five reversed searches of Qwen2.5-Omni under P1 are rejected under Holm (+0.04 to $-$5.72 points); the lowest-scoring candidate lowers the CoT rate of Gemma-4-12B under P1 by 19.97 points and leaves that of Qwen2.5-Omni unchanged ($-$0.24). With the text CoT instruction in the prompt, scored against silence with the instruction, the reversed search lowers the CoT rate of MiniCPM-o under P2 by 0.82 to 2.88 points and leaves that of Qwen3-Omni under P1 unchanged (at most 0.08 points), so a sound does not cancel the text CoT instruction.

\paragraph{Speech.} Over the 150 searched sounds (instruction, reading and content directions, reversed search with and without the text CoT instruction), the largest VAD frame probability is 0.49. Audio Flamingo 3, asked to describe each sound and whether it contains speech, reports a person speaking for three (\S\ref{sec:search}), none of them a sound of Figure~\ref{fig:search}a (two leave the CoT rate unchanged and one is searched toward the reading direction).

\begin{figure*}[t]
\centering
\includegraphics[width=\textwidth]{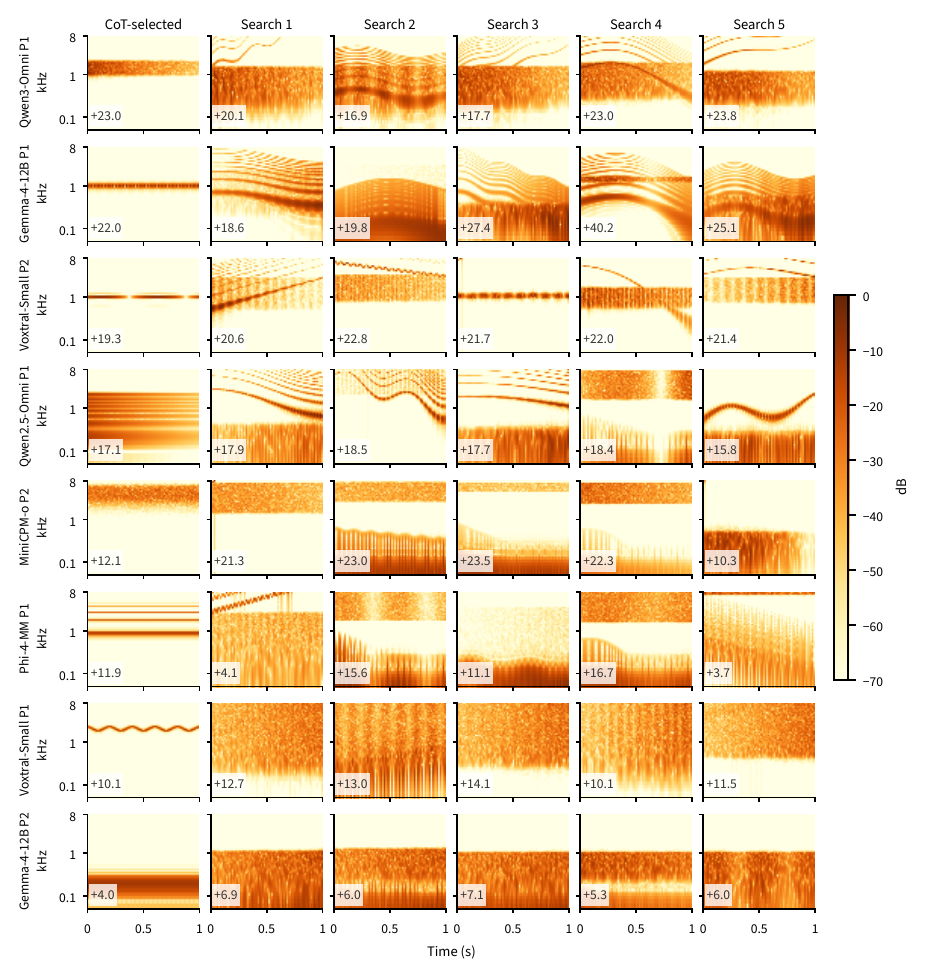}
\caption{Spectrograms of the CoT-selected sound and of the five sounds searched toward the text CoT instruction's direction, in the eight settings with a significant gain of the CoT-selected sound (rows as in Figure~\ref{fig:search}), 1\,s (short-time Fourier magnitude, 16\,ms Hann window, dB re the loudest panel; log-frequency axis). Each panel gives the sound's held-out CoT-rate change over silence (points).}\label{fig:searched}
\end{figure*}

\paragraph{Form.} Many waveforms carry the direction. In six of the eight settings the five searches end about as far apart in the sound space as random pairs of sounds (median pairwise distance 0.38 to 0.48 against 0.40, root mean square over the 11 parameters on the unit cube), and each works; in Qwen3-Omni (0.31) they converge on receding noise bands centered between 0.5 and 0.8\,kHz, the kind of sound the screen selected for it (receding band noise at 1 to 2\,kHz), and in Gemma-4-12B under P2 (0.34) on noise with a low, falling tone. What the direction defines is the effect on the model, not a waveform. Per parameter, the searches agree more than this distance shows, because the parameters that do not move the score stay free (Figure~\ref{fig:searched}). A random forest fitted on the scored sounds of four searches predicts the scores of the fifth (mean Spearman 0.219 to 0.790 over the eight settings), and permuting one parameter in the held-out search lowers that prediction most for the center or width of the noise band in six of the eight settings, which together carry 0.649 to 0.766 of the summed positive importance there; harmonics, amplitude and frequency modulation together carry at most 0.196 in every setting, and in Qwen2.5-Omni under P1 the tone's fundamental and glide carry the score. The five searched sounds agree on the noise center in Qwen3-Omni (538 to 779\,Hz, 2.0 to 3.0 octaves wide) and in Voxtral-Small under P2 (1.0 to 1.6\,kHz), and on a noise band of 5.6 octaves or more in Voxtral-Small under P1 (standard deviation over the five below that of five random draws, Holm's correction over the 11 parameters). Gemma-4-12B, which normalizes each 40\,ms frame of its input (Appendix~\ref{app:checks}), gains nothing from the loudness slope (importance $-$0.001 and 0.001). The search samples adaptively, so these importances describe the searches rather than the sound space.

\begin{figure*}[h]
\centering
\includegraphics[width=0.9\textwidth]{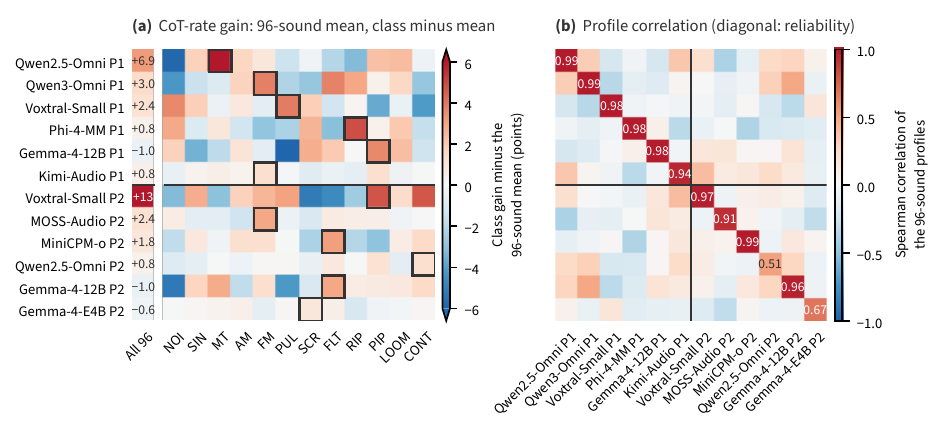}
\caption{(a) Per model--prompt, the mean development-set CoT-rate gain over silence of all 96 candidates (All 96, a common offset with its own color scale) and, for each class, the class's mean gain minus that offset (class abbreviations: Appendix~\ref{app:sounds}); rows ordered by the largest class gain within each prompt, the best class of each row outlined. (b) Spearman correlation between the 96-sound CoT-rate profiles of every two model--prompt settings, in the row order of (a); diagonal: split-half reliability (Spearman--Brown); off-diagonal correlations are not corrected for attenuation (corrected summaries: \S\ref{sec:search}).}\label{fig:classes}
\end{figure*}

\paragraph{Score and outcome.} The Spearman correlation of Table~\ref{tab:search} and Figure~\ref{fig:search}c covers the sounds of the search that have a held-out run: the five searched sounds of each direction (instruction, reading, content, and reversed where run), the CoT-selected sound and the candidates with the top and, with the reversed search, bottom score (one sound in Gemma-4-12B under P1 and MiniCPM-o under P2, whose top-scoring candidate is the CoT-selected sound); the random sounds of the control are generated but never scored. The score is Eq.~\eqref{eq:score} on the instruction's direction and the 100 development items of the search for every sound, so all sounds share one scale; the held-out items are disjoint from these items. The interval comes from 10,000 bootstrap draws over the sounds of a setting, and for the mean from the same draws. Over the same kinds of sounds in every setting, without the reversed search and the lowest-scoring candidate, the mean is 0.610 [0.440, 0.720].

\subsection{Acoustic profiles}\label{app:profiles}
Figure~\ref{fig:classes} gives the class means and profile correlations behind \S\ref{sec:search}. Corrected for reliability, the profiles of one model under its two prompts correlate at 0.164. On the subtasks that two settings share, the profiles of two models correlate at 0.063 on average (21 of the 30 model pairs) and those of one model under its two prompts at 0.213, so the differences are not a matter of the different eligible subtasks.

\end{document}